\documentclass[12pt]{article}
\usepackage{setspace}
\usepackage[english]{babel}
\usepackage[utf8]{inputenc}
\usepackage[margin=1.25in]{geometry}
\usepackage{graphicx}
\usepackage{parskip}
\usepackage{amsthm}
\usepackage{amsmath}
\usepackage{amsfonts}
\usepackage{mathtools}
\usepackage{bm}
\usepackage{booktabs}
\usepackage{framed}
\usepackage{xcolor}
\usepackage{epstopdf}
\usepackage{verbatim}
\usepackage[]{natbib}
\defcitealias{soep:2022}{SOEP, 2022}

\usepackage{pdflscape}
\usepackage{graphicx}
\usepackage{graphics}

\usepackage{blindtext}
\usepackage{dcolumn}
\usepackage{caption}
\usepackage[multiple, hang]{footmisc}
\usepackage{float}
\usepackage[caption = false]{subfig}
\usepackage{varwidth}
\usepackage{ragged2e}
\usepackage{rotating}
\usepackage{longtable}
\usepackage[font=footnotesize]{caption}
\usepackage[toc,page]{appendix}
\usepackage{ltxtable}
\usepackage{tabularx}
\usepackage{adjustbox}
\usepackage{ltablex,array}
\usepackage{tabu}
\usepackage{siunitx}
\usepackage{amssymb}
\usepackage{dsfont}
\usepackage{eurosym}
\usepackage{arydshln}
\usepackage{multirow}
\usepackage{bigints}
\usepackage{enumitem}
\usepackage{placeins}
\input{figures}

\usepackage[hidelinks,
            pdfauthor={Alexander Mayer and Dominik Wied},
            pdftitle={Conditional density estimation under endogeneity},
            bookmarks,
            bookmarksopen=true,
            bookmarksnumbered=true,
            pdfstartview={FitH},
            ]{hyperref}

\newtheorem{assumption}{Assumption}

\newtheorem{theorem}{Theorem}
\newtheorem{lemma}{Lemma}

\theoremstyle{remark}

\newcommand{\bk}{\color{black}}

\newcommand{\Pro}{\mathbb{P}}

\newcommand{\hF}{\widehat F}
\newcommand{\D}{\mathcal D}
\newcommand{\cY}{\mathcal Y}
\newcommand{\E}{\mathbb E}
\newcommand{\Pp}{\mathbb P}

\newcommand{\Kb}{\bar K}
\DeclareMathOperator{\Var}{{\sf var}}

\DeclareMathOperator*{\argmin}{\textnormal{\textsf{arg\,min}}}
\DeclareMathOperator*{\ssup}{\textnormal{\textsf{sup}}}
\DeclareMathOperator*{\mmax}{\textnormal{\textsf{max}}}
\DeclareMathOperator*{\iinf}{\textnormal{\textsf{inf}}}

\title{\vspace{-2cm} Structural density estimation under endogeneity}
\author{Alexander Mayer\footnote{email: \href{mailto:a.s.mayer@ese.eur.nl}{a.s.mayer@ese.eur.nl}} \\
{\it Erasmus University \& Tinbergen Institute}\\
  Rotterdam, The Netherlands\\\vspace{-1em}
  \and
Dominik Wied\footnote{email: \href{mailto:dwied@uni-koeln.de}{dwied@uni-koeln.de}}\\
{\it University of Cologne}\\
Cologne, Germany}
\date{\today}

\begin{document}

\maketitle

\begin{onehalfspace}
\begin{abstract}
We develop techniques for estimation and inference on the structural density, the derivative of the distribution structural
function, in a triangular model. We compare two estimators built on the same
distribution regression: one smooths the estimated distribution structural function with local polynomials, the other
differentiates the moment conditions. Both estimators coincide asymptotically for the local cubic specifications for which robust bias correction yields uniform confidence bands with asymptotically exact coverage. Simulations and applications to Engel curves and to a distributional Mincer earnings equation show the usefulness in finite samples.
\end{abstract}

\textbf{Keywords:} distribution regression, control function, local polynomial density estimation, robust bias correction

\textbf{JEL Classification:} C14, C26, J30
\end{onehalfspace}

\newpage

\section{Introduction}\label{sec:intro}

Empirical work with endogenous regressors increasingly targets not just mean effects but the effect on the entire distribution of the outcome. {\it Distribution regression} (DR), which models the conditional distribution function through a sequence of binary-choice models, is a particularly attractive solution \citep{foresiperacchi:1995,CFM2013}. In triangular models with endogeneity, the DR approach combined with a suitable control function targets the {\it distribution structural function} (DSF) as its estimand \citep{ImbensNewey2009,CFNSV2020,wied:2023}. Although the DSF describes the entire counterfactual distribution, many interesting questions might be better answered using its derivative, the \emph{structural density}. For example, comparing structural densities at two values of the endogenous regressor shows where the change moves probability mass. A single structural density also reveals whether the counterfactual distribution is uni- or bimodal. Moreover, at institutional thresholds (e.g., eligibility cutoffs), it shows bunching or discontinuities more clearly than a distribution function does \citep[see, e.g.,][]{Saez2010,KlevenWaseem2013,Kleven2016,McCrary2008}.

Unlike an empirical distribution function, the estimated DSF need not be monotone in finite samples, and it averages fitted binary-choice probabilities over an estimated control variable. Its sampling variability therefore has components that are absent from conventional kernel density estimation. Existing results for local polynomial distribution and density estimators \citep*{CJM2024} and for derivatives of function-valued parameters \citep{rothewied:2020} do not cover this setting directly. In our first empirical application to Engel-curves, treating the estimated DSF as an empirical distribution function would make the standard errors too small by a factor of up to three, depending on the expenditure level.

To address these issues, we discuss two ways of obtaining the structural density from the same DR model. The first estimator ({\it d}{\sf DSF}, henceforth) smooths the estimated DSF over a window of thresholds with a local polynomial and takes its slope, in the spirit of \citet{parzen:1979} and \citet*{CJM2024}. It requires binary-choice fits on a grid of thresholds and a monotonization step. The second approach ({\sf RW}, henceforth) extends \citet{rothewied:2020} by differentiating the population moment conditions that define the DR coefficients, and, unlike {\it d}{\sf DSF}, requires a binary-choice fit only at the threshold of interest. Both estimators are intuitive, easily implemented, and, when DR has only an intercept, reduce to the same kernel density estimator.

 {\it First}, our theoretical analysis shows that both estimators are driven by the same leading stochastic term and hence share the same asymptotic variance, while the smoothing biases generally differ. The bias difference is negligible relative to the standard deviation for local cubic estimators at the IMSE-optimal rate $h\asymp n^{-1/5}$, but for local quadratic estimators only under undersmoothing. {\it Second}, resorting to the Gaussian approximation of \citet{chernozhukov:2014b}, we show that uniform inference for the entire structural density can be conducted using robust bias correction \citep{CCT2014,CCF2018}. The standard errors use the influence function of the estimated DSF, which accounts for the estimated control, the binary-choice coefficients and the averaging over the control. Only the estimation of the coefficients matters to first order, because the other two parts are smooth in the threshold and become negligible after local differentiation. {\it Finally}, we propose a plug-in bandwidth selector and consider inference in the presence of a known discontinuity of the outcome distribution.

The methodological results are illustrated in simulations and two empirical applications. The first revisits the distributional Engel curves of \citet{CFNSV2020}, using 1,655 couples from the UK Family Expenditure Survey. As expenditure rises, probability mass shifts from high to low food shares, and correcting for endogeneity makes this shift about a third smaller. The second application considers a distributional Mincer-type earnings equation using German SOEP data \citepalias{soep:2022}. The earnings distribution has a mass point at the mini-job threshold of 450 euros. Correcting for endogeneity lowers the estimated density mainly at monthly incomes of about 1,370--2,630 euros, and the uniform band for this difference excludes zero in six of eight years. In both applications, the two estimators mostly lead to the same conclusions, but the moment-based estimator is more sensitive to binary-choice fits that rest on few observations, as in the simulations. For entire density curves with uniform confidence bands, we therefore recommend smoothing the estimated DSF, whereas the moment-based estimator remains attractive when the density is needed at a few points.

The rest of the paper is organized as follows. Section~\ref{sec:model} introduces the model and the structural density, and Section~\ref{sec:method} presents the two estimators. Section~\ref{sec:inference} develops their joint asymptotic behaviour, the uniform confidence bands and the bandwidth selector. Section~\ref{sec:mc} reports the simulations, Section~\ref{sec:app} the empirical applications, and Section~\ref{sec:concl} concludes. Appendix~\ref{app:proofs} states the assumptions and proves the main results, and the Supplement contains further proofs and theoretical results.

\section{Model}\label{sec:model}

Consider a triangular model
\citep[see, e.g.,][]{ImbensNewey2009,CFNSV2020} in which the outcome variable $Y$ depends on an endogenous
regressor $Y_2$ and a $p\times 1$ vector of exogenous
regressors $X$:
\[
Y=g(X,Y_2,\varepsilon),\qquad
Y_2=g_2(X,Z,\nu).
\]
Here, $Z$ is a $d_Z\times 1$ vector of excluded instruments,
$\varepsilon$ is a (possibly vector-valued) structural error, and $\nu$ is a scalar error. We assume
that $(\varepsilon,\nu)$ is independent of $(X,Z)$, that
$g_2$ is strictly increasing in $\nu$, and that $\nu$
is continuously distributed. Moreover, an {\sf IID} sample  $\{W_1,\ldots,W_n\}$ of length $n$ of independent copies $W=(X',Z',Y,Y_2)'$.

To account for the endogeneity of $Y_2$, we follow, among others, \cite{Wooldridge2015}, and resort to a so-called {\it control function}, $V$, that satisfies $\varepsilon\perp Y_2\mid(X,V)$. Put differently, conditioning on $(X,V)$ eliminates the dependence between the
endogenous regressor $Y_2$ and the structural disturbance $\varepsilon$. For example, under the assumptions above, \citet{ImbensNewey2009}
show that the conditional rank
\(
U=F_{Y_2\mid X,Z}(Y_2\mid X,Z)=F_\nu(\nu)
\)
is such a control variable
\citep[see also][]{CFNSV2020}.
Any one-to-one transformation of $U$ also satisfies
this property. In particular, under the location first
stage
\(
Y_2=(1,X',Z')\pi+\nu,
\)
the error term $V=Y_2-(1,X',Z')\pi=\nu$ is a valid
control variable too, since $U=F_\nu(V)$ (see, e.g., \citet{wied:2023} for an application to DR).

Given a control variable $V$, our object
of interest is the \emph{structural density}
$f(y\mid x,y_2)=\partial_y F(y\mid x,y_2)$,
associated with the \emph{distribution structural
function} (DSF)
\begin{equation}\label{objectofinterest}
F(y\mid x,y_2)
\coloneqq
\int
\Pro(Y\le y\mid X=x,Y_2=y_2,V=v)
\,{\sf d}F_V(v).
\end{equation}
Note that, since $V$ is also independent of $X$, $F(y\mid x,y_2)
=
\Pro(g(x,y_2,\varepsilon)\le y\mid X=x).$ That is, the distribution of the potential outcome when $Y_2$
is set to $y_2$, conditional on $X=x$. Despite the notation, it is not the conditional distribution of $Y$ given
$X=x$ and $Y_2=y_2$, from which it differs when $Y_2$ is endogenous. We discuss further assumptions needed for estimation and inference in the appendix. Importantly, whereas nonparametric identification of $F$ (and $f$) requires a common-support condition on the control variable \citep{ImbensNewey2009}, the semiparametric DR approach used below can relax this requirement \citep[Theorem 1]{CFNSV2020}.

\section{Two estimators of the structural density function}\label{sec:method}\label{sec:two}

\subsection{Differentiating the monotonized DSF ({\it d}{\sf DSF})}\label{sec:dr}\label{sec:lp}

The first estimator of the structural density is obtained by smoothing a monotonized
DR estimator of the DSF. To start with the latter, given a suitable
link function $\Lambda$ (here, either the standard normal or logistic
distribution function) we model the conditional distribution of $Y$ by
\[
\Pro(Y\le y\mid X=x,Y_2=y_2,V=v)
=
\Lambda(\ell(x,y_2,v)'\theta(y)),
\]
where $\theta(y)\in\mathbb R^d$ is a vector of
threshold-specific parameters and $\ell(x,y_2,v)\in\mathbb R^d$ a known vector of regressors. For example,
$\ell(x,y_2,v)=(1,x',y_2,v)'$ corresponds to a linear-index
specification, while \cite{CFNSV2020} choose $\ell$ to allow for interactions. We assume throughout that this model is correctly specified, so that $\theta(y)$
are the true coefficients and the estimator below targets the DSF of Eq.~\eqref{objectofinterest}.

The estimator of $F$ is constructed in four steps:

\begin{enumerate}

\item Estimate the control variable
$V_i=v_0(X_i,Z_i,Y_{2i})$, yielding
\(
\hat V_i=\hat v(X_i,Z_i,Y_{2i}).
\)

\item At each threshold $y$ (on a grid in the implementation), estimate
$\theta(y)$ by maximum likelihood for the binary response model $\Lambda(\tilde X_i'\theta(y))$, with the regressors
$\tilde X_i \coloneqq \ell(X_i,Y_{2i},\hat V_i)$.
This gives the threshold-specific estimate
$\hat\theta(y)$.

\item Average over the estimated control variable
at the point of interest $(x,y_2)$:
\[
\hat F(y\mid x,y_2) \coloneqq
\frac1n\sum_{i=1}^n
\Lambda(\ell(x,y_2,\hat V_i)'\hat\theta(y)).
\]

\item Monotonize the estimated distribution function
on a compact interval of thresholds by monotone rearrangement
\citep{dette:2008, CFG2010} or isotonic regression \citep{wied:2023}. We denote the monotonized estimate by $\hF_{\sf M}$.

\end{enumerate}

To summarize, $\hF_{\sf M}$ involves estimation uncertainty of the control, threshold-specific coefficients and averaging over the control, followed by monotonization. Only Step 2 contributes to the leading asymptotic uncertainty of the density estimator. The asymptotic results below cover finite-dimensional first stages, as in the residual-based control of \citet{wied:2023}. A function-valued alternative is the conditional-rank control of \citet{CFNSV2020}, could also be be accommodated at the expense of more technical detail. For example, the IV-DR estimator of \citet{wied:2023} uses the control function $V=v_0(X,Z,Y_2)$, where $v_0(x,z,y_2)=y_2-(1,x',z')\pi_0$ and its OLS estimator $\hat v(x,z,y_2)=y_2-(1,x',z')\hat\pi$, and a probit with $\ell(x,y_2,v)=(1,x',y_2,v)'$.
\citet{CFNSV2020} instead use the conditional-rank control $v_0(x,z,y_2)=F_{Y_2\mid X,Z}(y_2\mid x,z)$, estimated by first-stage DR as $\hat v(x,z,y_2)=\hat F_{Y_2\mid X,Z}(y_2\mid x,z)$, and, in their Engel-curve application, a logit with
\[
\ell(x,y_2,v)=(1,y_2)'\otimes(1,x')'\otimes(1,\Phi^{-1}(v))',
\]
where $\Phi$ is the standard normal distribution function. The interactions allow the effect of $y_2$ on the index to vary with $x$ and $v$.

Given $\hF_{\sf M}$, we introduce the {\it d}{\sf DSF} estimator. It fits a local polynomial in the threshold to the monotonized DSF of Step 4 and takes its slope, in the spirit of \citet{parzen:1979}. More specifically, let $K$ be a kernel supported on $[-1,1]$, define $K_h(u)=K(u/h)/h$, $r_p(u)=(1,u,\dots,u^p)'$ for an integer $p\ge1$, and denote by $e_j$ the unit vector that selects $j$th element. Then the {\it d}{\sf DSF} estimator is $\hat f_p(y\mid x,y_2)\coloneqq e_1'\hat\gamma_p(y),$ where
\begin{equation}\label{eq:lp}
\hat\gamma_p(y)\coloneqq \argmin\limits_{\gamma\in\mathbb R^{p+1}}\int
(\hF_{\sf M}(a\mid x,y_2)-r_p(a-y)'\gamma)^2K_h(a-y){\sf d}a.
\end{equation}
Eq.~\eqref{eq:lp} is akin to the local $L^2$ distribution estimator of \citet*[Section 5.2]{CJM2024}, applied, however, to the estimated DSF instead of an empirical distribution function. To aid the following discussion, it is convenient to note that, at interior points, where the window $[y-h,y+h]$ is not cut off, $\hat f_p(y\mid x,y_2)$ is the {\it local polynomial differentiation operator} $\D_{h,p}$, say, applied to $\hF_{\sf M}$:
\begin{equation}\label{eq:lp-closed}
\hat f_p(y\mid x,y_2)=\D_{h,p}\hF_{\sf M}(y),\qquad
\D_{h,p}g(y)\coloneqq \frac1h\int g(y+th)\,w_p(t)K(t)\,{\sf d}t,
\end{equation}
with $w_p(t)=e_1'\Gamma_p^{-1}r_p(t)$ and $\Gamma_p=\int r_p(t)r_p(t)'K(t)\,{\sf d}t$. In practice, $\hF$ is computed and monotonized on a fine grid of thresholds, and the integral in \eqref{eq:lp} is evaluated numerically (see the Supplement). As discussed below, we report the local quadratic estimator ($p=2$) and use the local cubic estimator ($p=3$) at the same IMSE-optimal bandwidth for inference.

\subsection{Differentiating the moment conditions}\label{sec:rw}

The second estimator follows \citet{rothewied:2020} and
differentiates the population moment condition defining the
DR coefficients. Write $\tilde X=\ell(X,Y_2,V)$ and
$\tilde x=\ell(x,y_2,V)$. At threshold $y$, the binary-choice log-likelihood is
\begin{align}\label{eq:loglik}
\mathcal L(y,W;\theta)=1\{Y\le y\}\log\Lambda(\tilde X'\theta)+1\{Y>y\}\log(1-\Lambda(\tilde X'\theta)),
\end{align}
and its score is
\begin{align}\label{eq:score}
s(y,W;\theta)
=
\tilde X\,\omega(\tilde X'\theta)
(1\{Y\le y\}-\Lambda(\tilde X'\theta)),
\qquad
\omega(u)=\frac{\lambda(u)}{\Lambda(u)(1-\Lambda(u))},
\end{align}
where $\lambda=\Lambda'$. Let $\theta(y)$ maximize
$\E[\mathcal L(y,W;\theta)]$ and define
$J(y)=\E[\partial_\theta s(y,W;\theta(y))]$.
The corresponding population DR curve is
$F(y\mid x,y_2)=\E[\Lambda(\tilde x'\theta(y))]$,
which is the DSF \eqref{objectofinterest}.

Differentiating $\E[ s(y,W;\theta(y))]=0$ with respect
to $y$ and applying the implicit function theorem gives
\[
\theta'(y)
=
-J(y)^{-1}\E[
\tilde X\,\omega(\tilde X'\theta(y))
f_{Y\mid\tilde X}(y\mid\tilde X)
].
\]
By the chain rule,
$F'(y\mid x,y_2)=A(y)'\theta'(y)$, where
$A(y)=\E[\lambda(\tilde x'\theta(y))\tilde x]$.
Defining the weight
\begin{equation}\label{eq:kappa}
\kappa(y,W)
=
-A(y)'J(y)^{-1}\tilde X\,
\omega(\tilde X'\theta(y)),
\end{equation}
which reweights each observation from the observed distribution to the counterfactual one,
we obtain
\begin{equation}\label{eq:fkappa}
F'(y\mid x,y_2)
=
\E[
\kappa(y,W)f_{Y\mid\tilde X}(y\mid\tilde X)
],
\end{equation}
which is the structural density. Although the weights $\kappa(y,W)$ need not be positive, they have, by Bayes' rule, an intuitive interpration as $\E[\kappa(y,W)\mid Y=y]=f(y\mid x,y_2)/f_Y(y)$, where $f_Y$ denotes
the marginal density of $Y$. That is, their conditional expectation measures the local adjustment from the observed to
the structural density.

Following \citet{rothewied:2020}, we estimate the structural density by replacing the unknown moments in Eq.~\eqref{eq:fkappa} by (smoothed) sample counterparts. At interior points, applying the local polynomial
operator $\D_{h,p}$ amounts to replacing
$1\{Y_i\le y\}$ by
$h^{-1}\Kb_p((Y_i-y)/h)$, where
\begin{align}\label{eq:eqkern}
    \Kb_p(s)\coloneqq \int_s^\infty w_p(t)K(t)\,dt
\end{align}
is the {\it equivalent kernel} associated with the local polynomial differentiation operator
$\D_{h,p}$, yielding
\begin{equation}\label{eq:rw}
\hat f_{\mathsf{RW},p}(y)
=
\frac1{nh}\sum_{i=1}^n
\hat\kappa(y,W_i)\,
\Kb_p\Big(\frac{Y_i-y}{h}\Big),
\end{equation}
where $\hat\kappa$ replaces the population quantities
by $\hat\theta(y)$, $\hat V_i$, and sample analogues
of $A(y)$ and $J(y)$. For the logistic link, $\omega\equiv1$ and
the score is the moment function
$\tilde X(1\{Y\le y\}-\Lambda(\tilde X'\theta))$ of
\citet{rothewied:2020}. Without a control variable,
\eqref{eq:rw} with $p\in\{1,2\}$ is then their estimator.
For other links we use the score, which carries the weight
$\omega$ and defines $\hat\theta(y)$. As for the first construction,
$p=2$ is used for point estimation and $p=3$ for
inference. Unlike the first estimator, this approach
does not require estimating the DSF over a grid
of thresholds.

\section{Asymptotic analysis}\label{sec:inference}
\subsection{Limiting distribution}\label{sec:lin}\label{sec:var}\label{sec:compare}

The two estimators are based on the same DR model but differ in what is smoothed: $\hat f_p$ takes the local polynomial
slope of the estimated DSF over a window of thresholds around $y$, whereas $\hat f_{\mathsf{RW},p}$ applies kernel
smoothing directly to the observed outcomes, with weights determined by the DR fit at $y$. If the model includes only an intercept, $\hF$ boils down to the empirical distribution function, $\hat\kappa(y,W_i)=1$, and, as a consequence, both estimators reduce to the same kernel density estimator. In general, however, the estimators differ. Smoothing the estimated DSF requires
binary response fits on a grid of thresholds and monotonization, but yields a smooth estimator that for $p\le2$, is nonnegative. Differentiating the moment conditions, on the other hand, requires a fit only at a candidate $y$, which is
computationally attractive when evaluating the density at a few points, but involves the inverse information matrix of
that DR fit. Moreover, $\hat f_{\mathsf{RW},p}$ is not guaranteed to be
nonnegative in finite samples. Despite these differences, we show in Theorem~\ref{thm:equiv} that the two estimators have the same leading stochastic
component and asymptotic variance, although their smoothing biases generally differ. The bias difference is negligible
relative to the standard deviation for $p=3$ at $h\asymp n^{-1/5}$ and for $p=2$ under undersmoothing, yielding
first-order equivalence.

This is best seen by noting that, uniformly in $y$, the DSF estimator satisfies
$\hF(y)-F(y)=n^{-1}\sum_{i=1}^n\Psi(y,W_i)+o_p(n^{-1/2})$, with an {\it influence function} $\Psi$
\citep[see, e.g.,][]{NeweyMcFadden1994} that has one part for each estimation step: ($i$) the first-step estimation of
the control function, ($ii$) the binary-response estimation at $y$, and ($iii$) the averaging over the control variable
(see Section~S1 of the Supplement for details). The monotonization in Step 4 adds no term, because it changes $\hF$ only by
$o_p(n^{-1/2})$ (Lemma~\ref{lem:iso}). While the estimation uncertainty of ($i$) and ($iii$) enter smoothly in $y$, uncertainty stemming from ($ii$) involves an indicator such that
$\Psi(y,W)=\kappa(y,W)1\{Y\le y\}+\Psi^s(y,W)$, where the weight $\kappa$ is given by Eq.~\eqref{eq:kappa} and $y \mapsto \Psi^s(y,\cdot)$ is smooth and represents ($i$) and ($iii$). Local polynomial differentiation
turns the indicator into the equivalent kernel from Eq.~\eqref{eq:eqkern},
$\D_{h,p}1\{Y\le\cdot\}(y)=h^{-1}\Kb_p((Y-y)/h)$,
while the smooth component contributes only at a lower order.
Consequently, both estimators have the same leading stochastic term,
$\kappa(y,W)h^{-1/2}\Kb_p((Y-y)/h)$, although their different
smoothing operations generally produce different biases
(Appendix~\ref{app:B2}).

Before stating the main result, fix $(x,y_2)$ and a compact interval $\cY=[y_L,y_U]$ on which
$f(\cdot\mid x,y_2)$ is bounded away from zero, the band region.
Write
$\sigma_\Psi^2(y)=
\E[\kappa(y,W)^2f_{Y\mid\tilde X}(y\mid\tilde X)]$
for the variance density of the common leading term. For the moment-based estimator, let
$m_y(t)=\E[\kappa(y,W)f_{Y\mid\tilde X}(t\mid\tilde X)]$ and $m_{h,p}(y)=\int\Kb_p(s)\,m_y(y+sh)\,ds$. Then
$m_y(y)=f(y)$ by \eqref{eq:fkappa}, and $m_{h,p}(y)$ is the smoothed target of $\hat f_{\mathsf{RW},p}$, in which the
weight $\kappa(y,W)$ is held fixed as $t$ varies.

\begin{theorem}\label{thm:equiv}
Let Assumptions~\ref{ass:dr} and~\ref{ass:band} hold with $q\geq4$, let both estimators
use the same kernel and bandwidth, and
write $\sigma_p^2(y)=\sigma_\Psi^2(y)R(\Kb_p)$, with $R(g)=\int g^2$, $\mu_j=\int t^jK(t)\,dt$, $C_K=\mu_4/(6\mu_2)$,
$\mathcal V(y)=\sigma_2^2(y)$ and $\mathcal B(y)=C_Kf^{\prime\prime}(y)$.
\begin{enumerate}[label=\textnormal{($\alph*$)}]
\item For $p\in\{1,2,3\}$, suppose $h\asymp n^{-\tau}$ with $\tau\in(0,1/3)$.
The centred estimators satisfy
\begin{multline*}
\ssup_{y\in\cY}\sqrt{nh}|(\hat f_p-\D_{h,p}F)(y)-(\hat f_{\mathsf{RW},p}-m_{h,p})(y)|\\
=O_p\Big(\sqrt{h\log n}+\frac1{\sqrt{nh^3}}\Big)=o_p(1),
\end{multline*}
and both estimators have the same asymptotic variance, $\sigma_p^2(y)/(nh)$.
\item Fix $y\in\cY$ and suppose that $m_y(t)$ is three times continuously
differentiable in $t$ near $y$, and let $\mathcal B_{\mathsf{RW}}(y)=C_Km_y''(y)$. If $h=cn^{-1/5}$ for some $c>0$, then, for
$Z_2\sim {\cal N}(0,\mathcal V(y))$,
\[
\sqrt{nh}
\begin{bmatrix}
\hat f_2(y)-f(y)\\
\hat f_{\mathsf{RW},2}(y)-f(y)
\end{bmatrix}
\xrightarrow{d}
\begin{bmatrix}
Z_2+c^{5/2}\mathcal B(y)\\
Z_2+c^{5/2}\mathcal B_{\mathsf{RW}}(y)
\end{bmatrix}.
\]
In particular,
\(
\sqrt{nh}(\hat f_2-\hat f_{\mathsf{RW},2})(y)\xrightarrow{p}c^{5/2}(\mathcal B-\mathcal B_{\mathsf{RW}})(y).
\)

If instead $h\asymp n^{-\tau}$ with $\tau\in(1/5,1/3)$, then $\sqrt{nh}(\hat f_2-\hat f_{\mathsf{RW},2})(y)\xrightarrow{p}0$,
and this conclusion holds uniformly on $\cY$ if $\ssup_{y\in\cY,\,|t-y|\le\bar h}|\partial_t^2m_y(t)|<\infty$.
\item Fix $y\in\cY$ and suppose that $m_y(t)$ is three times continuously
differentiable in $t$ near $y$. If $h\asymp n^{-1/5}$, then, for $Z_3\sim N(0,\sigma_3^2(y))$,
\[
\sqrt{nh}
\begin{bmatrix}
\hat f_3(y)-f(y)\\
\hat f_{\mathsf{RW},3}(y)-f(y)
\end{bmatrix}
\xrightarrow{d}
\begin{bmatrix}Z_3\\Z_3\end{bmatrix}.
\]
If, in addition, $\partial_t^3m_y(t)$ is bounded uniformly for $y\in\cY$ and $|t-y|\le\bar h$, then
\[
\ssup_{y\in\cY}\sqrt{nh}\,|\hat f_3(y)-\hat f_{\mathsf{RW},3}(y)|
=O_p\Big(\sqrt{h\log n}+\frac1{\sqrt{nh^3}}+\sqrt{nh}\,h^3\Big)=o_p(1).
\]
The uniform conclusion also holds for $h\asymp n^{-\tau}$ with $\tau\in(1/7,1/3)$.
\end{enumerate}
\end{theorem}

The required regularity conditions are collected in the appendix.

Note that estimating the control variable does not affect the leading asymptotic distribution of either density estimator. Its contribution to the influence function of the estimated DSF is smooth in the threshold and therefore asymptotically negligible after local-polynomial differentiation and normalization by \(\sqrt{nh}\). The two constructions have the same leading stochastic term and asymptotic variance ($\mathcal V(y)/(nh)$ for $p=2$) but generally
different smoothing biases for $p=2$, $h^2\mathcal B(y)=C_Kh^2f^{\prime\prime}(y)$ and
$h^2\mathcal B_{\mathsf{RW}}(y)=C_Kh^2m_y''(y)$. The two coincide, for example, if $\kappa(\cdot,W)$ is
locally constant in the threshold, and in general neither construction dominates. For $p=3$ at $h\asymp n^{-1/5}$ the
bias difference is negligible relative to the standard deviation, and so it is for $p=2$ under undersmoothing.

\subsection{Uniform confidence bands}\label{sec:band}

As shown by Theorem~\ref{thm:equiv}, the smoothing bias of the local quadratic ($p=2$) estimators is generally not asymptotically negligible for inference at the IMSE-optimal bandwidth of order $h\asymp n^{-1/5}$. We therefore use the local cubic estimator ($p=3$) to implement
robust bias correction (RBC) in the spirit of \citet{CCT2014, CCF2018}. To illustrate, note that at interior points with a symmetric kernel, $\hat f_1=\hat f_2$, and the local polynomial normal
equations yield the exact identity
\begin{equation}\label{eq:rbc}
\hat f_3(y)=\hat f_2(y)-\widehat{B}_h(y),
\qquad
\widehat{B}_h(y)
\coloneqq h^2\frac{\mu_4}{\mu_2}e_3'\hat\gamma_3(y),
\end{equation}
where $\widehat{B}_h$ estimates `automatically' the leading smoothing
bias of $\hat f_2$ (see the Supplement). That is, bias correction at the same bandwidth reproduces the higher-order estimator, so that the remaining smoothing bias is that of $\hat f_3$, $\sqrt{nh}(\D_{h,3}F-f)(y)=O(\sqrt{nh}\,h^3)=o(1)$ for
$h\asymp n^{-1/5}$ (see \citealp[Remark 7]{CCT2014}).

To take the additional sampling variability due to RBC into account, we use $\hat f_3$, rather than $\hat f_2$, for inference. In particular, let $\psi_{h,p}(y,W)=\sqrt h\,\D_{h,p}\Psi(\cdot,W)(y)$
denote the influence function of $\sqrt{nh}(\hat f_p-\D_{h,p}F)(y)$, so that
$\sqrt{nh}(\hat f_p-\D_{h,p}F)(y)=n^{-1/2}\sum_{i=1}^n\psi_{h,p}(y,W_i)+o_p(1)$ (see Appendix~\ref{app:B2}). Moreover, let $\mathbb G_{h,3}$ be a centred
Gaussian process with correlation function
\(
\rho_{h,3}(y,y')=\operatorname{\sf corr}(\psi_{h,3}(y,W),\psi_{h,3}(y',W)),
\)
and let $c_{1-\alpha}$ be the $(1-\alpha)$ quantile of $\ssup_{y\in\cY}|\mathbb G_{h,3}(y)|$.

\begin{theorem}\label{thm:rbc}
Let Assumptions~\ref{ass:dr} and \ref{ass:band} hold and let
$h=h_n$ be deterministic with $h\asymp n^{-\tau}$,
$\tau\in(1/7,\,1/3)$. Then the studentized supremum statistic
\[
T_n=\ssup_{y\in\cY}
\sqrt{nh}\left|\frac{\hat f_3(y)-f(y)}{\sigma_{h,3}(y)}\right|,
\]
with $\sigma^2_{h,p}(y)=\Var[\psi_{h,p}(y,W)]$, admits
\begin{equation}\label{eq:gauss}
\ssup_{t\in\mathbb R}
|
\Pp(T_n\le t)
-\Pp(\ssup_{y\in\cY}|\mathbb G_{h,3}(y)|\le t)
|\longrightarrow0,
\end{equation}
and
\[
\Pp(
f(y)\in[\hat f_3(y) \pm c_{1-\alpha}\sigma_{h,3}(y)/\sqrt{nh}]
\ \textnormal{for all }y\in\cY
)\longrightarrow1-\alpha.
\]
\end{theorem}

Note that the admissible range of bandwidths contains the IMSE-optimal rate
$\tau=1/5$ of Eq.~\eqref{eq:himse}. The proof (Appendix~\ref{app:B3}) follows Theorems 3 and 4 of \citet{cattaneo:2024}. In practice, $\sigma_{h,3}(y)$ and
$\rho_{h,3}$ are unknown. Both can be estimated from the sample analogue of the influence function, while $c_{1-\alpha}$ can be replaced by the corresponding quantile, $\hat c_{1-\alpha}$, say, of the Gaussian multiplier bootstrap of \citet{CCK2016}, following the confidence-band
construction of \citet[Section 3.1]{cattaneo:2024} (see the Supplement for details). With the resulting estimate
$\hat\sigma_{h,3}(y)$ of $\sigma_{h,3}(y)$, the feasible confidence band is
\begin{equation}\label{eq:band}
\widehat{\mathrm{CB}}_{1-\alpha}(y)
=[
\hat f_3(y)\pm\hat c_{1-\alpha}\hat\sigma_{h,3}(y)/\sqrt{nh}
],\qquad y\in\cY.
\end{equation}
As discussed in the Supplement, the band has asymptotic coverage $1-\alpha$. Recall that the
band is centred at $\hat f_3$, whereas the reported point estimate is $\hat f_2$.

For comparison, an uncorrected band centred at $\hat f_2$ also has asymptotically exact coverage under
undersmoothing, $h\asymp n^{-\tau}$ with $\tau\in(1/5,1/3)$ (see the Supplement).

The same construction for the moment-based estimator also has asymptotically exact coverage under additional conditions
(see the Supplement), and the two bands agree to first order by
Theorem~\ref{thm:equiv}. Since the moment-based estimate is less stable in small samples (Section~\ref{sec:mc}), we
base the bands on $\hat f_3$ and report the moment-based band as a check. Bands for contrasts between two structural densities from the same sample, such as the effect of changing the
endogenous regressor, use the influence function of the difference (see the
Supplement).

\subsection{Bandwidth selection and implementation}\label{sec:bw}

In view of Theorem~\ref{thm:equiv}, the leading bias and variance of
$\hat f_2(y)$ are $h^2\mathcal B(y)$ and
$(nh)^{-1}\mathcal V(y)$, respectively, whose dependence on $(x,y_2)$ is implicitly understood. An approximate MSE-optimal bandwidth choice is then given by
\begin{equation}\label{eq:himse}
h_{\sf{IMSE}}
\coloneqq
\left[
\frac{\int_{\cY}\mathcal V(y)\,dy}
{4\int_{\cY}\mathcal B(y)^2\,dy}
\right]^{1/5}n^{-1/5}.
\end{equation}

We replace the unknown bias and variance terms in the preceding display by consistent sample counterparts based on pilot bandwidths $h_B$ and $h_V$,
\[
\hat{\mathcal B}(y) \coloneqq
\frac{\mu_4}{\mu_2}\,e_3'\hat\gamma_{4,h_B}(y),
\qquad
\hat{\mathcal V}(y)
\coloneqq  \frac{h_V}{n}\sum_{i=1}^n(e_1'\hat\gamma^{(i)}_{1,h_V}(y))^2,
\]
see, e.g., \citet{CJM2020,CJM2022} for similar plug-in estimators. Here, $\hat\gamma_{4,h_B}$ is the local quartic fit of Eq.~\eqref{eq:lp} to the
estimated DSF, and its third element estimates $f^{\prime\prime}(y)/6$. For the variance we use $\hat\gamma^{(i)}_{1,h_V}$, which is the local linear fit of
Eq. \eqref{eq:lp} to the centred estimated influence function
$t\mapsto\hat\Psi(t,W_i)-n^{-1}\sum_{j=1}^n\hat\Psi(t,W_j)$ in place of $\hF$. The latter is the variance estimator of \citet[Section 3]{CJM2020} with the influence function of the DSF in place of that of the empirical distribution function. The pilot $h_B$ must
exceed $h$, because a third derivative cannot be estimated consistently at $h\asymp n^{-1/5}$.
The Supplement gives the conditions, for example $h_B\asymp n^{-1/9}$ and $h_V\asymp n^{-1/5}$. The feasible
counterpart of \eqref{eq:himse}
\begin{equation}\label{eq:hdirect}
\hat h_{\mathrm{IMSE}}
\coloneqq
\left[
\frac{\int_{\cY}\hat{\mathcal V}(y)\,dy}
{4\int_{\cY}\hat{\mathcal B}(y)^2\,dy}
\right]^{1/5}n^{-1/5}
\end{equation}
satisfies $\hat h_{\mathrm{IMSE}}/h_{\mathrm{IMSE}}\to_p1$, and we use it for the local quadratic point estimator and
the local cubic estimator underlying the RBC bands. The band \eqref{eq:band} remains valid when $h$ is
replaced by $\hat h_{\mathrm{IMSE}}$ (under additional
conditions stated in the Supplement). An analogous result holds under the corresponding moment-based regularity conditions (see the Supplement).
The moment-based estimator uses the same bandwidth, although its bias constant is
$\mathcal B_{\mathsf{RW}}$ rather than $\mathcal B$ (Theorem~\ref{thm:equiv}(b)). Its IMSE-optimal bandwidth is
\eqref{eq:himse} with $\mathcal B_{\mathsf{RW}}$ in place of $\mathcal B$, of the same order $n^{-1/5}$ but with a
different constant, which does not affect the validity of its RBC band.
\bk

\section{Simulations}\label{sec:mc}

\begin{figure}[t]
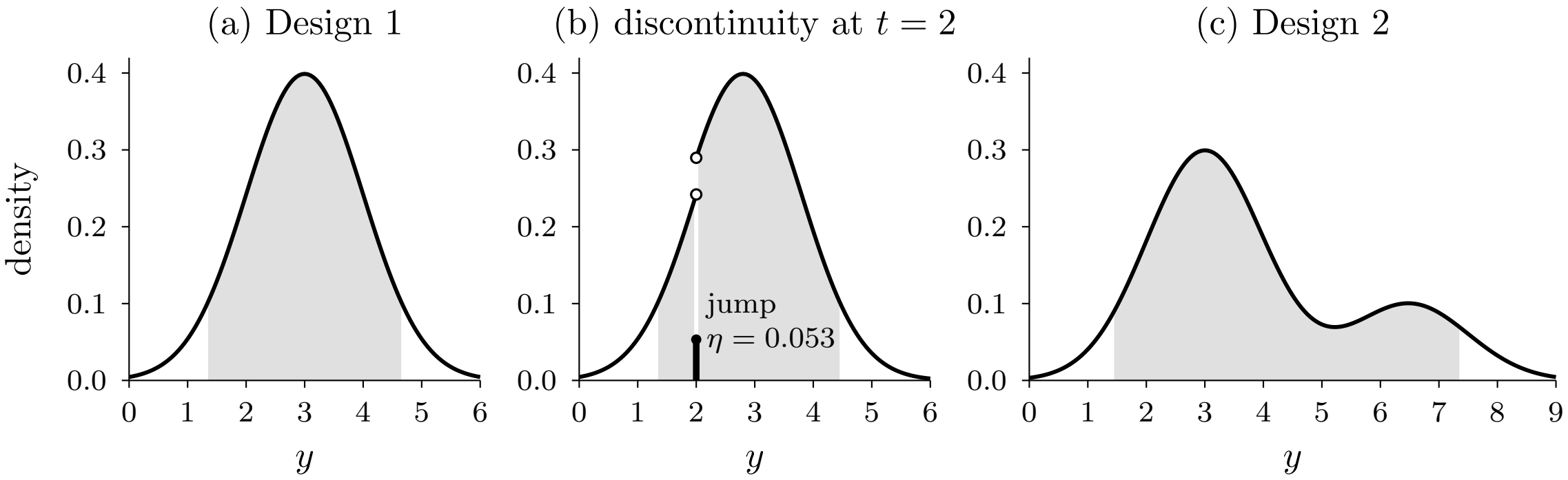

\centering
\FigTrueDensity
\caption{True structural density $f(y\mid1,1)$ in the simulations. (a) Design 1: $\phi(y-3)$. (b) Design 1 with a
discontinuity at $t=2$: the continuous density $f_c$ jumps from $0.242$ to $0.290$ at $t$ (open circles:
one-sided limits), and the spike is the jump $\eta=0.053$ of $F$ at $t$, a probability mass, not a density. (c) Design 2: the mixture
$0.75\,\phi(y-3)+0.25\,\phi(y-6.5)$, with modes $0.30$ at $3$ and $0.10$ at $6.5$ and a dip of $0.07$ at $5.2$.
Shaded: band region $\cY$, which excludes $t$ in (b).}\label{fig:mc_truth}
\end{figure}

The following Monte Carlo experiments are based on two designs: The structural density under Design 1 is unimodal while Design 2 implies a bimodal density. Both designs are special cases of the triangular model introduced in Section~\ref{sec:model}:
\begin{eqnarray*}
Y = 1+X+Y_2+\beta B+\varepsilon, \qquad Y_2 = 1+X+Z+V,
\end{eqnarray*}
where $X$ and $Z$ are standard normal, $(\varepsilon,V)$ is bivariate normal with zero mean, unit variances and
correlation $\rho\in \{0,0.7\}$, and $B$ is a binary covariate, independent of $(X,Z,\varepsilon,V)$, with $\Pro(B=1)=0.25$. The
first stage is a location model, so that its error $V$ is a valid control variable (Section~\ref{sec:model}), and the
correlation between $\varepsilon$ and $V$ makes $Y_2$ endogenous.

{\it First}, in Design 1 we set $\beta=0$, so that $B$ plays no role. The structural density at $x=y_2=1$,
$f(y\mid1,1)=\phi(y-3)$, is displayed in Figure~\ref{fig:mc_truth} ($a$), where we highlight also the region $\cY$ that ranges from the $5\%$ to the $95\%$ quantile. In what follows we suppress the dependence on the point $(x,y_2)$. {\it Second}, inspired by the mini-job threshold in the second empirical application, we consider a variant of Design 1 with a known discontinuity at $t=2$: $F(y)=F_c(y)+\eta\mathbf 1\{y\ge t\}$, where
$\eta\coloneqq F(t)-F(t^{-})=0.053$ is the jump size, and the continuous part $F_c$, say, has a density
$f_c$ that also jumps at $t$ from $0.242$ to $0.290$, as shown in Figure~\ref{fig:mc_truth} ($b$). Note that the IV-DR model remains correctly specified, and DR estimates both limits of the DSF at $t$, using $\mathbf 1\{Y_i\le t\}$ and $\mathbf 1\{Y_i<t\}$ \citep*{CFMW2020}.
Smoothing across $t$ would add a spike of order $1/h$ near the discontinuity, which RBC does not
remove. We therefore estimate the mass by $\hat\eta=\hF(t)-\hF(t^{-})$  and $f_c$ on
either side of $t$ by \eqref{eq:lp}. Local polynomials adapt
automatically to the boundary this creates at $t$ \citep[e.g.,][]{CJM2020}. Additional details are delegated to the Supplement. In the simulations we use $\cY=[1.35,2)\cup(2,4.45]$ and the same bandwidth on both
sides. {\it Third}, in Design 2, inspired by the full-time indicator in the second empirical application, we set $\beta=3.5$ such that
the structural estimand (Figure~\ref{fig:mc_truth} (c)) is the bimodal mixture $0.75\,\phi(y-3)+0.25\,\phi(y-6.5)$ on $\cY$ that ranges from the $5\%$ to the $95\%$ quantile.

We use 1{,}000 replications with $n\in\{250,500,1000\}$. In each, $\hF$ is computed by probit IV-DR on a grid of mesh
$0.05$ that extends $\cY$ by $2.2$ on each side and is monotonized by rearrangement (isotonic regression yields
practically the same results). Both estimators use the Epanechnikov kernel and the plug-in bandwidth $\hat h$ of
Eq.~\eqref{eq:hdirect}, with pilots $h_B=3n^{-1/9}$ and $h_V=2n^{-1/5}$, and square-root RBC bands
 with bootstrap-$t$ critical values from $199$ bootstrap samples, at the nominal coverage $95\%$ (see Supplement for details). We also report our estimator without it
({\sf noCF}), with binary-choice fits on $(1,X,Y_2)$ (in Design 2 also $B$), no first stage and its own plug-in bandwidth.
The square-root bands are obtained by applying the delta method to the square root of the local cubic estimator and
squaring. For {\it d}{\sf DSF}, this gives the band \eqref{eq:band}, with the bootstrap-$t$ critical value $\hat c^{\,*}_{1-\alpha}$
in place of $\hat c_{1-\alpha}$, shifted upward by $(\hat c^{\,*}_{1-\alpha})^2\hat\sigma_{h,3}(y)^2/(4nh\hat f_3(y))$. The
shift is asymptotically negligible but may mitigate the finite-sample asymmetry of the studentized statistic where the
density is small (see
\citealp[Theorem 6.20]{Wasserman2006} for this construction with histograms).
Tables~\ref{tab:mc1} and~\ref{tab:mc2} report the bandwidths, estimation errors, and uniform-band coverage and width for $\rho=0$ and $\rho=0.7$, respectively. Each table presents Design 1, its discontinuity variant, and Design 2 in Panels A--C.

\begin{table}[tp]\centering\scriptsize\setlength{\tabcolsep}{2.5pt}\renewcommand{\arraystretch}{0.96}
\begin{tabular}{@{}l ccc@{\hspace{9pt}}ccc@{\hspace{9pt}}ccc@{}}
\toprule
 & \multicolumn{3}{c}{$n=250$} & \multicolumn{3}{c}{$n=500$} & \multicolumn{3}{c}{$n=1{,}000$}\\
\cmidrule(lr){2-4}\cmidrule(lr){5-7}\cmidrule(l){8-10}
 & {\it d}{\sf DSF} & {\sf RW} & {\sf noCF} & {\it d}{\sf DSF} & {\sf RW} & {\sf noCF} & {\it d}{\sf DSF} & {\sf RW} & {\sf noCF}\\
\midrule
\multicolumn{10}{@{}l}{\textbf{A. Design 1}}\\
\addlinespace[1.5pt]
\quad $h_{\mathrm{IMSE}}$ & \multicolumn{2}{c}{1.41} & -- & \multicolumn{2}{c}{1.23} & -- & \multicolumn{2}{c}{1.07} & --\\
\quad $\hat h$: mean  & \multicolumn{2}{c}{1.30} & 1.26 & \multicolumn{2}{c}{1.16} & 1.13 & \multicolumn{2}{c}{1.03} & 1.01\\
\quad \quad s.d.      & \multicolumn{2}{c}{0.17} & 0.15 & \multicolumn{2}{c}{0.13} & 0.12 & \multicolumn{2}{c}{0.09} & 0.09\\
\addlinespace[1.5pt]
\quad bias            & 0.0225 & 0.0136 & 0.0194 & 0.0195 & 0.0096 & 0.0175 & 0.0153 & 0.0059 & 0.0144\\
\quad $L_1$           & 0.0458 & 0.0593 & 0.0421 & 0.0351 & 0.0407 & 0.0326 & 0.0270 & 0.0300 & 0.0251\\
\quad $L_2$           & 0.0576 & 0.0786 & 0.0533 & 0.0447 & 0.0531 & 0.0413 & 0.0342 & 0.0385 & 0.0317\\
\quad $L_\infty$      & 0.0892 & 0.1686 & 0.0826 & 0.0714 & 0.1074 & 0.0666 & 0.0570 & 0.0767 & 0.0531\\
\addlinespace[3pt]
\quad coverage (\%)   & 92.3 & 97.2 & 94.3 & 93.1 & 95.6 & 93.0 & 94.7 & 94.7 & 94.9\\
\quad width           & 0.527 & 0.719 & 0.507 & 0.389 & 0.481 & 0.364 & 0.290 & 0.334 & 0.269\\
\midrule
\multicolumn{10}{@{}l}{\textbf{B. Design 1 with a discontinuity at $t=2$}}\\
\addlinespace[1.5pt]
\quad $h_{\mathrm{IMSE}}$ & \multicolumn{2}{c}{1.39} & -- & \multicolumn{2}{c}{1.21} & -- & \multicolumn{2}{c}{1.05} & --\\
\quad $\hat h$: mean  & \multicolumn{2}{c}{0.71} & 0.70 & \multicolumn{2}{c}{0.65} & 0.65 & \multicolumn{2}{c}{0.61} & 0.61\\
\quad \quad s.d.      & \multicolumn{2}{c}{0.15} & 0.15 & \multicolumn{2}{c}{0.13} & 0.13 & \multicolumn{2}{c}{0.13} & 0.12\\
\addlinespace[1.5pt]
\quad bias            & 0.0064 & 0.0082 & 0.0043 & 0.0067 & 0.0048 & 0.0054 & 0.0055 & 0.0025 & 0.0052\\
\quad $L_1$           & 0.0767 & 0.0888 & 0.0710 & 0.0558 & 0.0613 & 0.0517 & 0.0413 & 0.0442 & 0.0378\\
\quad $L_2$           & 0.1031 & 0.1204 & 0.0960 & 0.0751 & 0.0824 & 0.0693 & 0.0553 & 0.0591 & 0.0508\\
\quad $L_\infty$      & 0.2486 & 0.3063 & 0.2337 & 0.1843 & 0.2052 & 0.1718 & 0.1399 & 0.1489 & 0.1296\\
\addlinespace[3pt]
\quad coverage (\%)   & 95.7 & 98.0 & 95.3 & 95.2 & 96.3 & 94.4 & 93.1 & 94.0 & 94.6\\
\quad \quad below $t$ & 99.5 & 99.8 & 98.6 & 98.8 & 98.8 & 98.9 & 98.7 & 98.5 & 98.8\\
\quad \quad above $t$ & 96.2 & 98.2 & 96.6 & 96.4 & 97.5 & 95.5 & 94.3 & 95.4 & 95.8\\
\quad width           & 0.918 & 1.150 & 0.889 & 0.643 & 0.704 & 0.616 & 0.471 & 0.507 & 0.440\\
\midrule
\multicolumn{10}{@{}l}{\textbf{C. Design 2}}\\
\addlinespace[1.5pt]
\quad $h_{\mathrm{IMSE}}$ & \multicolumn{2}{c}{1.44} & -- & \multicolumn{2}{c}{1.26} & -- & \multicolumn{2}{c}{1.09} & --\\
\quad $\hat h$: mean  & \multicolumn{2}{c}{1.30} & 1.27 & \multicolumn{2}{c}{1.17} & 1.14 & \multicolumn{2}{c}{1.04} & 1.02\\
\quad \quad s.d.      & \multicolumn{2}{c}{0.15} & 0.14 & \multicolumn{2}{c}{0.11} & 0.10 & \multicolumn{2}{c}{0.08} & 0.08\\
\addlinespace[1.5pt]
\quad bias            & 0.0140 & $>100$ & 0.0116 & 0.0119 & 0.0056 & 0.0107 & 0.0096 & 0.0035 & 0.0089\\
\quad $L_1$           & 0.0290 & $>100$ & 0.0269 & 0.0224 & 0.0278 & 0.0208 & 0.0174 & 0.0198 & 0.0163\\
\quad $L_2$           & 0.0379 & $>100$ & 0.0352 & 0.0292 & 0.0372 & 0.0271 & 0.0229 & 0.0264 & 0.0215\\
\quad $L_\infty$      & 0.0710 & $>100$ & 0.0661 & 0.0563 & 0.0950 & 0.0525 & 0.0457 & 0.0638 & 0.0432\\
\addlinespace[3pt]
\quad coverage (\%)   & 97.2 & 99.6 & 97.5 & 92.6 & 97.0 & 93.5 & 94.4 & 95.8 & 93.7\\
\quad width           & 0.408 & 0.948 & 0.407 & 0.283 & 0.353 & 0.271 & 0.208 & 0.242 & 0.196\\
\bottomrule
\end{tabular}
\caption{Monte Carlo results for $\rho=0$. {\it d}{\sf DSF} is $\hat f_2$, while $\hat f_2$ without the control function is denoted by {\sf noCF} and $\hat f_{\mathsf{RW},2}$ is denoted by {\sf RW}.
$h_{\mathrm{IMSE}}$ is given by Eq.~\eqref{eq:himse}. $L_1$, $L_2$, $L_\infty$ are average
absolute, root average squared, and average largest absolute error, respectively. Empirical coverage (\%) of the nominal $95\%$ uniform bands and {\it width} denotes median width over replications of the average width. Entries above 100 are shown as $>100$.}\label{tab:mc1}

\end{table}

\begin{table}[tp]\centering\scriptsize\setlength{\tabcolsep}{2.5pt}\renewcommand{\arraystretch}{0.96}
\begin{tabular}{@{}l ccc@{\hspace{9pt}}ccc@{\hspace{9pt}}ccc@{}}
\toprule
 & \multicolumn{3}{c}{$n=250$} & \multicolumn{3}{c}{$n=500$} & \multicolumn{3}{c}{$n=1{,}000$}\\
\cmidrule(lr){2-4}\cmidrule(lr){5-7}\cmidrule(l){8-10}
 & {\it d}{\sf DSF} & {\sf RW} & {\sf noCF} & {\it d}{\sf DSF} & {\sf RW} & {\sf noCF} & {\it d}{\sf DSF} & {\sf RW} & {\sf noCF}\\
\midrule
\multicolumn{10}{@{}l}{\textbf{A. Design 1}}\\
\addlinespace[1.5pt]
\quad $h_{\mathrm{IMSE}}$ & \multicolumn{2}{c}{1.46} & -- & \multicolumn{2}{c}{1.27} & -- & \multicolumn{2}{c}{1.11} & --\\
\quad $\hat h$: mean  & \multicolumn{2}{c}{1.30} & 1.21 & \multicolumn{2}{c}{1.17} & 1.07 & \multicolumn{2}{c}{1.04} & 0.94\\
\quad \quad s.d.      & \multicolumn{2}{c}{0.17} & 0.15 & \multicolumn{2}{c}{0.12} & 0.10 & \multicolumn{2}{c}{0.09} & 0.07\\
\addlinespace[1.5pt]
\quad bias            & 0.0220 & 31.2 & 0.0690 & 0.0182 & 0.0161 & 0.0698 & 0.0147 & 0.0108 & 0.0726\\
\quad $L_1$           & 0.0440 & 3.88 & 0.0740 & 0.0337 & 0.0449 & 0.0706 & 0.0268 & 0.0328 & 0.0713\\
\quad $L_2$           & 0.0562 & $>100$ & 0.0877 & 0.0429 & 0.0597 & 0.0813 & 0.0341 & 0.0427 & 0.0795\\
\quad $L_\infty$      & 0.0879 & $>100$ & 0.1257 & 0.0695 & 0.1333 & 0.1172 & 0.0576 & 0.0915 & 0.1157\\
\addlinespace[3pt]
\quad coverage (\%)   & 95.0 & 98.8 & 63.6 & 94.1 & 95.7 & 38.9 & 94.3 & 94.9 & 10.8\\
\quad width           & 0.525 & 0.885 & 0.615 & 0.386 & 0.512 & 0.441 & 0.291 & 0.352 & 0.322\\
\midrule
\multicolumn{10}{@{}l}{\textbf{B. Design 1 with a discontinuity at $t=2$}}\\
\addlinespace[1.5pt]
\quad $h_{\mathrm{IMSE}}$ & \multicolumn{2}{c}{1.45} & -- & \multicolumn{2}{c}{1.26} & -- & \multicolumn{2}{c}{1.10} & --\\
\quad $\hat h$: mean  & \multicolumn{2}{c}{0.71} & 0.70 & \multicolumn{2}{c}{0.65} & 0.63 & \multicolumn{2}{c}{0.61} & 0.58\\
\quad \quad s.d.      & \multicolumn{2}{c}{0.15} & 0.16 & \multicolumn{2}{c}{0.13} & 0.13 & \multicolumn{2}{c}{0.11} & 0.12\\
\addlinespace[1.5pt]
\quad bias            & 0.0092 & 28.9 & 0.0839 & 0.0055 & 0.0073 & 0.0788 & 0.0054 & 0.0051 & 0.0798\\
\quad $L_1$           & 0.0775 & 3.77 & 0.1065 & 0.0562 & 0.0646 & 0.0906 & 0.0416 & 0.0464 & 0.0830\\
\quad $L_2$           & 0.1044 & $>100$ & 0.1408 & 0.0753 & 0.0864 & 0.1142 & 0.0554 & 0.0613 & 0.1000\\
\quad $L_\infty$      & 0.2459 & $>100$ & 0.3470 & 0.1805 & 0.2101 & 0.2761 & 0.1341 & 0.1480 & 0.2270\\
\addlinespace[3pt]
\quad coverage (\%)   & 97.1 & 98.7 & 80.0 & 94.4 & 96.4 & 53.5 & 94.0 & 95.6 & 22.5\\
\quad \quad below $t$ & 99.1 & 99.6 & 100.0 & 97.9 & 99.0 & 99.9 & 98.4 & 99.2 & 97.0\\
\quad \quad above $t$ & 98.0 & 99.1 & 80.0 & 96.5 & 97.4 & 53.6 & 95.4 & 96.4 & 23.1\\
\quad width           & 0.936 & 1.440 & 1.134 & 0.651 & 0.741 & 0.708 & 0.481 & 0.526 & 0.506\\
\midrule
\multicolumn{10}{@{}l}{\textbf{C. Design 2}}\\
\addlinespace[1.5pt]
\quad $h_{\mathrm{IMSE}}$ & \multicolumn{2}{c}{1.48} & -- & \multicolumn{2}{c}{1.29} & -- & \multicolumn{2}{c}{1.12} & --\\
\quad $\hat h$: mean  & \multicolumn{2}{c}{1.30} & 1.22 & \multicolumn{2}{c}{1.17} & 1.08 & \multicolumn{2}{c}{1.04} & 0.96\\
\quad \quad s.d.      & \multicolumn{2}{c}{0.15} & 0.13 & \multicolumn{2}{c}{0.11} & 0.09 & \multicolumn{2}{c}{0.08} & 0.07\\
\addlinespace[1.5pt]
\quad bias            & 0.0135 & $>100$ & 0.0374 & 0.0110 & 0.262 & 0.0385 & 0.0091 & 0.0074 & 0.0397\\
\quad $L_1$           & 0.0281 & $>100$ & 0.0393 & 0.0214 & 0.0550 & 0.0367 & 0.0168 & 0.0212 & 0.0356\\
\quad $L_2$           & 0.0369 & $>100$ & 0.0519 & 0.0282 & 8.31 & 0.0477 & 0.0219 & 0.0284 & 0.0452\\
\quad $L_\infty$      & 0.0696 & $>100$ & 0.0960 & 0.0547 & 2.99 & 0.0894 & 0.0438 & 0.0738 & 0.0857\\
\addlinespace[3pt]
\quad coverage (\%)   & 98.5 & 99.4 & 88.4 & 93.5 & 97.8 & 64.4 & 93.6 & 95.3 & 30.5\\
\quad width           & 0.434 & 6.266 & 0.510 & 0.279 & 0.379 & 0.317 & 0.206 & 0.252 & 0.227\\
\bottomrule
\end{tabular}
\caption{Monte Carlo results for $\rho=0.7$.}\label{tab:mc2}
\end{table}

When $Y_2$ is exogenous (Table~\ref{tab:mc1}), all three estimators seem to correctly identify the estimand, with {\sf noCF} having $L_2$ errors about $6$--$8\%$ below those of our {\it d}{\sf DSF} estimator, with slightly narrower bands. This is the modest cost of including an unnecessary control. Still, {\it d}{\sf DSF} performs well: across the three designs its uniform-band coverage ranges from $92.3$ to $97.2\%$, close to the nominal $95\%$, and its $L_2$ error decreases with $n$. In Design 1 (Panel A), the mean plug-in bandwidth approaches the IMSE benchmark as the sample size increases. With the discontinuity (Panel B), one-sided fits give substantially smaller bandwidths, but {\it d}{\sf DSF} coverage remains between $93.1$ and $95.7\%$. Here, the benchmark $h_{\mathrm{IMSE}}$ is computed from the interior bias and variance constants of Eq.~\eqref{eq:himse} on both sides of $t$, whereas $\hat h$ is based on one-sided fits, whose boundary effects at $t$ are not negligible at these sample sizes. The moment-based estimator ({\sf RW}) is generally less precise than {\it d}{\sf DSF}, with larger $L_2$ errors and wider bands despite occasionally smaller bias. Its instability is most visible in bimodal Design 2 (Panel C): at $n=250$, a few poorly conditioned probit fits produce estimation errors exceeding 100, while {\it d}{\sf DSF} and {\sf noCF} remain stable. The problem vanishes for large sample sizes.

With $\rho=0.7$ (Table~\ref{tab:mc2}), endogeneity makes the control function essential as illustrated by the poor performance of {\sf noCF}. By contrast, {\it d}{\sf DSF} does its job with empirical coverage  close to the nominal one. {\sf RW} struggles when $n$ is small due to poorly conditioned DR-fits. In particular in the bimodal Design 2 (Panel C), {\it d}{\sf DSF} remains stable, whereas {\sf RW} is much more sensitive. The main reason for instability stems from the inverse information matrix in the {\sf RW} weights, whereas {\it d}{\sf DSF} uses fitted probabilities bounded between zero and one.

\section{Empirical applications}\label{sec:app}

We consider two empirical applications to ($a$) distributional Engel curves and to ($b$) earnings and education. As in the Monte Carlo experiment, we compute the two estimators of the structural density: $\hat f_p$
of Eq.~\eqref{eq:lp} ({\it d}{\sf DSF}) and the moment-based $\hat f_{\mathsf{RW},p}$ of Eq.~\eqref{eq:rw} ({\sf RW}), both using the OLS residual of the first-stage regression of $Y_2$ on $(1,X,Z)$ as control function. The two estimators share the control, the
kernel, the local polynomial weights, the band region and the bandwidth, which is chosen according to Eq.~\eqref{eq:hdirect}.  For comparison, we consider again {\it d}{\sf DSF} without a control function ({\sf noCF}). All bands use
bootstrap-$t$ critical values, as in the simulations, with 199 bootstrap samples in which all
steps are re-estimated at the original bandwidths. The Supplement reports how often a binary-choice fit does not
converge in a bootstrap sample and how such samples are treated.

\subsection{Distributional Engel curves}\label{sec:engel}

We follow, among others, \citet{CFNSV2020} and consider a subsample of the 1995 {\it UK Family
Expenditure Survey} comprising  $n=1{,}655$ couples with at most two children and
an employed head aged 20 to 55. The outcome $Y$ is the budget share of food, the endogenous regressor $Y_2$ the
logarithm of total expenditure, the instrument $Z$ the logarithm of the head's gross earnings, and $X$ an indicator for
children. Total expenditure is potentially endogenous because it is measured with error and reflects transitory shocks that also
move the measured food share. Earnings, on the other hand, are argued to be less affected by both and are assumed to affect the food share only through total expenditure. With a first-stage $F$ statistic of $579$, the instrument is strong. We evaluate the structural distribution at the
$0.1$, $0.25$, $0.5$, $0.75$ and $0.9$ quantiles of log total expenditure (129, 167, 222, 298 and 403 pounds per
week) and average over the children indicator with its sample share. $\hF$ is computed on a grid of mesh $0.0025$ and rearranged, the band region is the range between
the $2.5\%$ and $97.5\%$ quantiles of $\hF_{\sf M}(\cdot\mid x,y_2)$.

\begin{figure}[t]
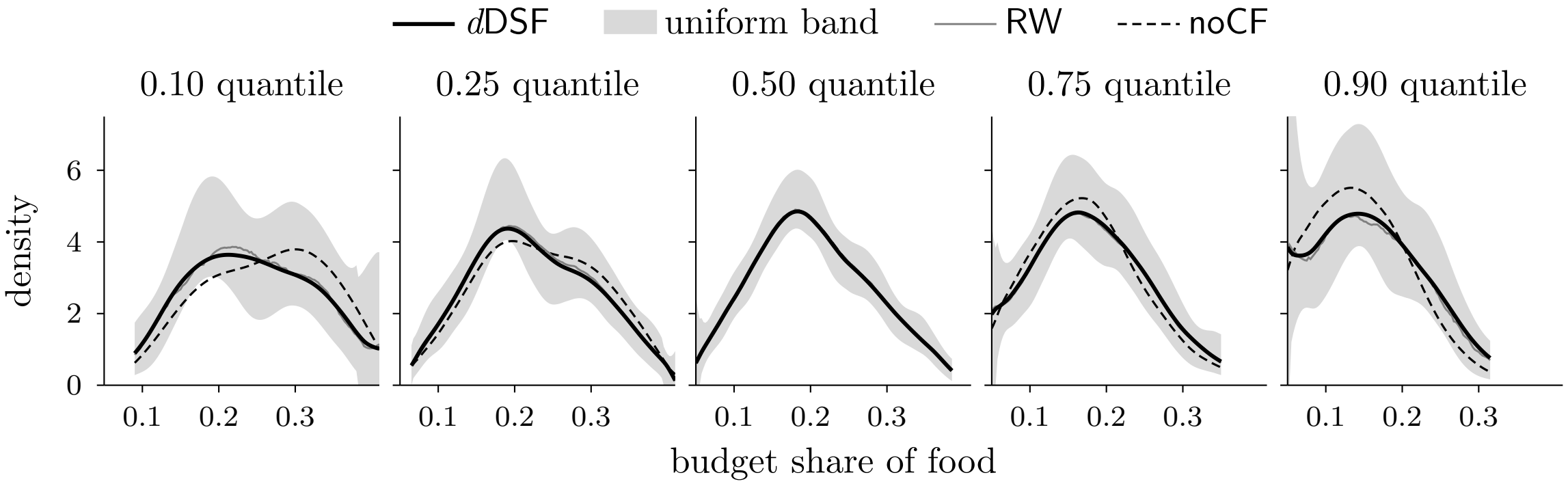
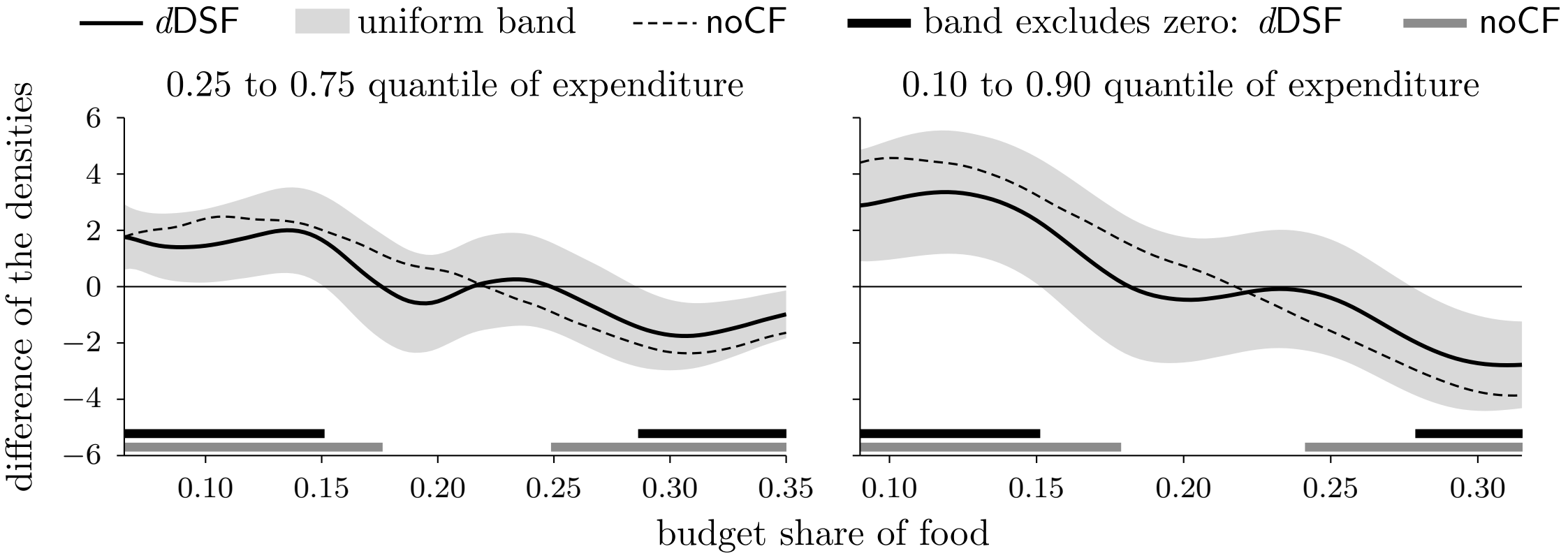

\centering
\subfloat[densities at five expenditure levels]{\FigEngelDens}\\
\subfloat[differences between two expenditure levels]{\FigEngelContrasts}
\caption{Density of the food budget share at quantiles of log total expenditure. (a) Point estimates with the IV-DR
control, {\it d}{\sf DSF} (solid, with its square-root RBC band shaded) and {\sf RW} (thin grey), and {\sf noCF} (dashed).
(b) Differences between the densities at two expenditure levels, bias-corrected: {\it d}{\sf DSF} with the IV-DR control (solid,
with its uniform band shaded) and {\sf noCF} (dashed). Bars at the bottom: food shares at which the band excludes zero
(black for {\it d}{\sf DSF}, grey for {\sf noCF}). The bands are centred at the
bias-corrected estimates, not at the plotted point estimates in (a).}\label{fig:engel_dens}
\end{figure}

Figure~\ref{fig:engel_dens} ($a$) displays the structural density of the food share at the five expenditure levels. As expenditure rises, the mode falls from $0.21$ to $0.14$ ($0.22$ to $0.13$ with {\sf RW}) and the peak rises from $3.6$ ($3.9$) to about $4.8$. Treating $\hF$ as the empirical distribution function of $n=1{,}655$ observations would understate the standard errors by a factor of about $1.1$ at the median of total expenditure, $1.7$ at its quartiles and $3$ at its $0.1$ and $0.9$ quantiles. Figure~\ref{fig:engel_dens} ($b$) shows the difference between structural densities at selected expenditure levels. It thus shows how the distribution of the food share changes when total expenditure is raised, from the $0.25$ to the $0.75$ quantile (left) and from the $0.1$ to the $0.9$ quantile (right). A positive density difference at a given food budget share indicates that shares near this value are more likely under the higher-expenditure distribution. From the $0.25$ to the $0.75$ quantile of total expenditure, the (uniform) confidence band (see Section~\ref{sec:band}) lies above zero at food shares between $0.065$ and $0.15$ and below zero between $0.29$ and $0.35$. The comparison between the $0.1$ and $0.9$ quantiles yields similar intervals ($0.09$ to $0.15$ and $0.28$ to $0.315$, respectively). As total expenditure increases, low food budget shares become more likely and high shares less likely: probability mass shifts from high to low food shares, a distributional version of Engel's law.
Note that correcting for the endogeneity of expenditure makes the
distributional response about a third smaller, in line with the flatter mean Engel curve.

\subsection{Earnings and education in the SOEP}\label{sec:soep}

The second application uses the German SOEP \citepalias{soep:2022}. The outcome $Y$ is log monthly gross labour income, the endogenous regressor $Y_2$ is years of education, and $X$ contains experience, its square and a full-time indicator. Following, among others, \citet{wied:2023}, we instrument education with the mother's education. That paper also gives evidence that the exclusion restriction is plausible with our data. Our annual samples for 2013--2020 contain $1{,}174$ to $1{,}771$ observations each. Since the mother's education is mainly recorded for younger respondents, this is an early-career sample (median age 24--26 years). The instrument is relatively strong with first-stage $F$ statistics ranging from $50$ to $120$. Gross income has a mass point at the mini-job threshold of 450 euros, accounting for $3.6\%$ to $6.0\%$ of observations in 2014--2020. For 2013, when the threshold rose from 400 to 450 euros, we exclude $[\log 400,\log 450]$ from density estimation.

\begin{figure}[tp]
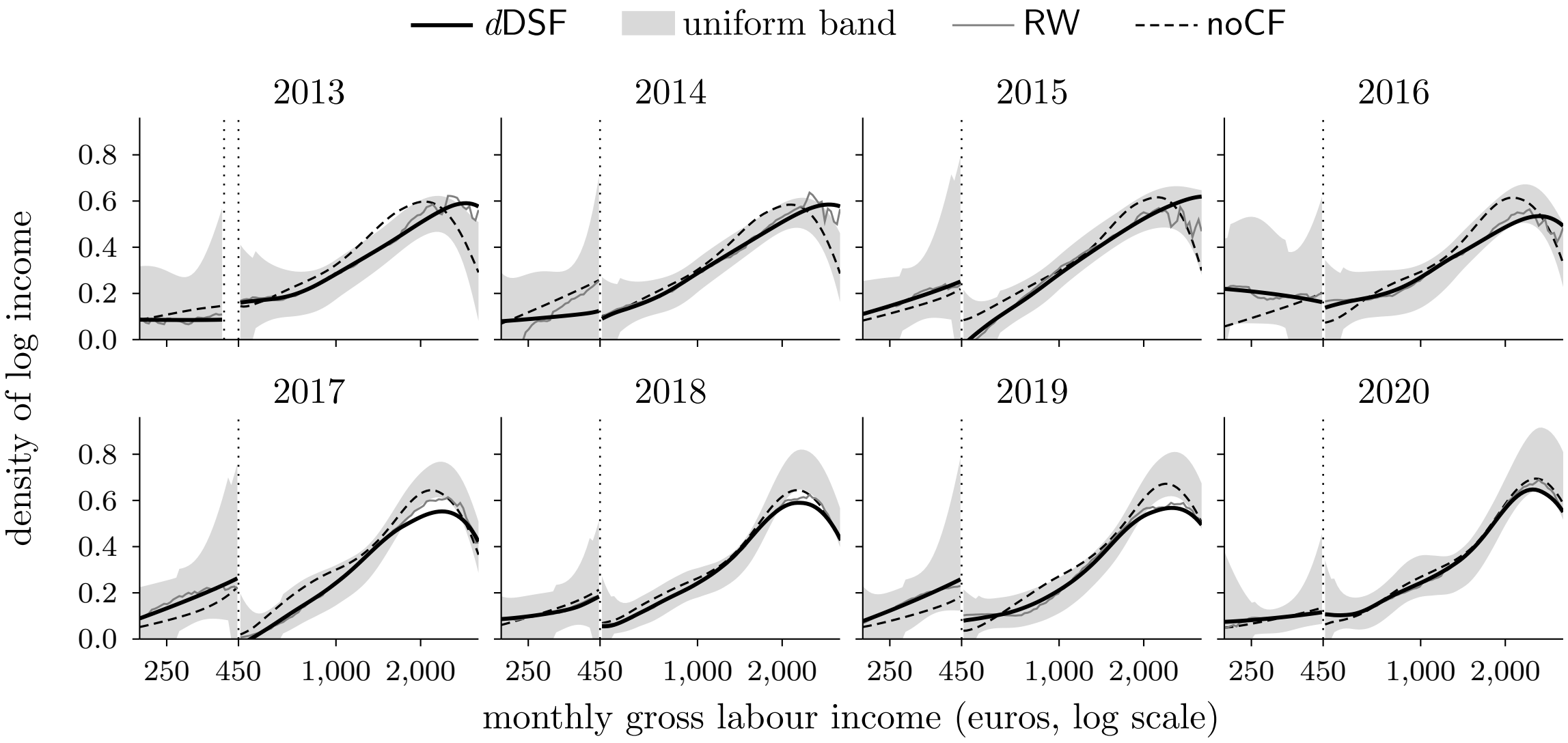

\centering
\subfloat[densities]{\FigSoepDens}\\
\subfloat[differences between the IV-DR density and the density without the control function]{\FigSoepDiff}
\caption{Density of log gross income at 13 years of education (experience 3 years, full-time indicator averaged), 2013--2020.
(a) Point estimates with the IV-DR control, {\it d}{\sf DSF} ($\hat f_2$, solid, with its square-root RBC band, joint with
the size of the discontinuity, shaded) and {\sf RW} ($\hat f_{\mathsf{RW},2}$, thin grey), and {\sf noCF} (dashed).
(b) {\it d}{\sf DSF} with the IV-DR control minus {\sf noCF}: bias-corrected difference (solid) with its uniform
band (shaded and cut off next to the threshold, where it widens) and difference of the point estimates (dashed). Bars at
the bottom: incomes at which the band excludes zero. Dotted vertical line: the threshold of 450 euros (2013: the
excluded window $[400,450]$). The bands are centred at the bias-corrected estimates, not at the plotted point estimates
(robust bias correction).}\label{fig:app_dens}
\end{figure}

We evaluate the density at 13 years of education (secondary education) and three years of experience, averaging over the full-time indicator with its sample share. The evaluation range $\cal Y$ is between the $2.5\%$ and $97.5\%$ quantiles of $\hF$, $[5.30,8.075]$ in log income (200 to 3,213 euros). We use separate plug-in bandwidths on either side of the threshold and joint square-root RBC bands for the continuous density and the probability mass. At 13 years of education, the densities with and without the control function look similar
(Figure~\ref{fig:app_dens}a), as do the distribution functions in the 2020 analysis of \citet{wied:2023}. Nevertheless,
the uniform band for their difference (Section~\ref{sec:band}) excludes zero in six of the eight years, though not in
2020: the IV-DR density is lower mainly at monthly incomes of about 1,370--2,630 euros (Figure~\ref{fig:app_dens}b). The moment-based estimator reaches the
same conclusion. With bandwidths multiplied by $0.8$ and $1.2$, our band excludes zero in five and seven years,
respectively.

In 2014--2020, the estimated probability mass at 450 euros is $1.7\%$ to $4.0\%$, with standard errors of $0.8$ to
$2.0$ percentage points. In 2013, the excluded window $[400,450]$ carries $8.3\%$ (standard error $2.8$ percentage
points). In most years the continuous density is lower just above the threshold than just below it
(Figure~\ref{fig:app_dens}a), as notch theory predicts \citep{KlevenWaseem2013}, although the bands are wide there. These
features describe the income distribution and should not be interpreted as causal effects of the mini-job rules.

\section{Conclusion}\label{sec:concl}

This paper extends the control-function approach to nonseparable models \citep{ImbensNewey2009,CFNSV2020,Wooldridge2015} from structural distribution functions to densities, building on the IV-DR estimator of \citet{wied:2023}. It applies local polynomial methods for distributions and conditional densities (\citealp{fan:1996}; \citealp*{CJM2024}; \citealp{cattaneo:2024}) to an estimated distribution function that depends on a generated regressor. Our uniform bands follow the construction of \citet{cattaneo:2024} for conditional densities. The two estimators agree to first order, but smoothing the estimated DSF is more stable in finite samples, and we recommend it for entire density curves with uniform bands.

A natural extension is a first stage estimated by machine learning, for example of the conditional distribution of
$Y_2$ given $(X,Z)$ as control variable \citep{ImbensNewey2009}. The extension to such function-valued first stages is not covered by the present results. Debiased, Neyman-orthogonal versions of
the DR moment conditions with cross-fitting \citep{CCDDHNR2018} would remove the first-order effect of the
first stage and relax this requirement.

\bibliographystyle{chicago}
\bibliography{bibl,bibl_add}

\begin{thebibliography}{}

\bibitem[\protect\citeauthoryear{Calonico, Cattaneo, and Farrell}{Calonico et~al.}{2018}]{CCF2018}
Calonico, S., M.~D. Cattaneo, and M.~H. Farrell (2018).
\newblock On the effect of bias estimation on coverage accuracy in nonparametric inference.
\newblock {\em Journal of the American Statistical Association\/}~{\em 113\/}(522), 767--779.

\bibitem[\protect\citeauthoryear{Calonico, Cattaneo, and Titiunik}{Calonico et~al.}{2014}]{CCT2014}
Calonico, S., M.~D. Cattaneo, and R.~Titiunik (2014).
\newblock Robust nonparametric confidence intervals for regression-discontinuity designs.
\newblock {\em Econometrica\/}~{\em 82\/}(6), 2295--2326.

\bibitem[\protect\citeauthoryear{Cattaneo, Chandak, Jansson, and Ma}{Cattaneo et~al.}{2024}]{cattaneo:2024}
Cattaneo, M.~D., R.~Chandak, M.~Jansson, and X.~Ma (2024).
\newblock Boundary adaptive local polynomial conditional density estimators.
\newblock {\em Bernoulli\/}~{\em 30\/}(4), 3193--3223.

\bibitem[\protect\citeauthoryear{Cattaneo, Jansson, and Ma}{Cattaneo et~al.}{2020}]{CJM2020}
Cattaneo, M.~D., M.~Jansson, and X.~Ma (2020).
\newblock Simple local polynomial density estimators.
\newblock {\em Journal of the American Statistical Association\/}~{\em 115\/}(531), 1449--1455.

\bibitem[\protect\citeauthoryear{Cattaneo, Jansson, and Ma}{Cattaneo et~al.}{2022}]{CJM2022}
Cattaneo, M.~D., M.~Jansson, and X.~Ma (2022).
\newblock lpdensity: Local polynomial density estimation and inference.
\newblock {\em Journal of Statistical Software\/}~{\em 101\/}(2), 1--25.

\bibitem[\protect\citeauthoryear{Cattaneo, Jansson, and Ma}{Cattaneo et~al.}{2024}]{CJM2024}
Cattaneo, M.~D., M.~Jansson, and X.~Ma (2024).
\newblock Local regression distribution estimators.
\newblock {\em Journal of Econometrics\/}~{\em 240\/}(2), 105074.

\bibitem[\protect\citeauthoryear{Chernozhukov, Chetverikov, Demirer, Duflo, Hansen, Newey, and Robins}{Chernozhukov et~al.}{2018}]{CCDDHNR2018}
Chernozhukov, V., D.~Chetverikov, M.~Demirer, E.~Duflo, C.~Hansen, W.~Newey, and J.~Robins (2018).
\newblock Double/debiased machine learning for treatment and structural parameters.
\newblock {\em The Econometrics Journal\/}~{\em 21\/}(1), C1--C68.

\bibitem[\protect\citeauthoryear{Chernozhukov, Chetverikov, and Kato}{Chernozhukov et~al.}{2014}]{chernozhukov:2014b}
Chernozhukov, V., D.~Chetverikov, and K.~Kato (2014).
\newblock Gaussian approximation of suprema of empirical processes.
\newblock {\em The Annals of Statistics\/}~{\em 42\/}(4), 1564--1597.

\bibitem[\protect\citeauthoryear{Chernozhukov, Chetverikov, and Kato}{Chernozhukov et~al.}{2016}]{CCK2016}
Chernozhukov, V., D.~Chetverikov, and K.~Kato (2016).
\newblock Empirical and multiplier bootstraps for suprema of empirical processes of increasing complexity, and related {G}aussian couplings.
\newblock {\em Stochastic Processes and their Applications\/}~{\em 126\/}(12), 3632--3651.

\bibitem[\protect\citeauthoryear{Chernozhukov, Fern{\'a}ndez-Val, and Galichon}{Chernozhukov et~al.}{2010}]{CFG2010}
Chernozhukov, V., I.~Fern{\'a}ndez-Val, and A.~Galichon (2010).
\newblock Quantile and probability curves without crossing.
\newblock {\em Econometrica\/}~{\em 78\/}(3), 1093--1125.

\bibitem[\protect\citeauthoryear{Chernozhukov, Fern{\'a}ndez-Val, and Melly}{Chernozhukov et~al.}{2013}]{CFM2013}
Chernozhukov, V., I.~Fern{\'a}ndez-Val, and B.~Melly (2013).
\newblock Inference on counterfactual distributions.
\newblock {\em Econometrica\/}~{\em 81\/}(6), 2205--2268.

\bibitem[\protect\citeauthoryear{Chernozhukov, Fern{\'a}ndez-Val, Melly, and W{\"u}thrich}{Chernozhukov et~al.}{2020}]{CFMW2020}
Chernozhukov, V., I.~Fern{\'a}ndez-Val, B.~Melly, and K.~W{\"u}thrich (2020).
\newblock Generic inference on quantile and quantile effect functions for discrete outcomes.
\newblock {\em Journal of the American Statistical Association\/}~{\em 115\/}(529), 123--137.

\bibitem[\protect\citeauthoryear{Chernozhukov, Fern{\'a}ndez-Val, Newey, Stouli, and Vella}{Chernozhukov et~al.}{2020}]{CFNSV2020}
Chernozhukov, V., I.~Fern{\'a}ndez-Val, W.~Newey, S.~Stouli, and F.~Vella (2020).
\newblock Semiparametric estimation of structural functions in nonseparable triangular models.
\newblock {\em Quantitative Economics\/}~{\em 11\/}(2), 503--533.

\bibitem[\protect\citeauthoryear{Dette and Volgushev}{Dette and Volgushev}{2008}]{dette:2008}
Dette, H. and S.~Volgushev (2008).
\newblock Non-crossing non-parametric estimates of quantile curves.
\newblock {\em Journal of the Royal Statistical Society Series B: Statistical Methodology\/}~{\em 70\/}(3), 609--627.

\bibitem[\protect\citeauthoryear{Fan and Gijbels}{Fan and Gijbels}{1996}]{fan:1996}
Fan, J. and I.~Gijbels (1996).
\newblock {\em Local Polynomial Modelling and its Applications}.
\newblock London: Chapman \& Hall.

\bibitem[\protect\citeauthoryear{Foresi and Peracchi}{Foresi and Peracchi}{1995}]{foresiperacchi:1995}
Foresi, S. and F.~Peracchi (1995).
\newblock The conditional distribution of excess returns: An empirical analysis.
\newblock {\em Journal of the American Statistical Association\/}~{\em 90}, 451--466.

\bibitem[\protect\citeauthoryear{Imbens and Newey}{Imbens and Newey}{2009}]{ImbensNewey2009}
Imbens, G.~W. and W.~K. Newey (2009).
\newblock Identification and estimation of triangular simultaneous equations models without additivity.
\newblock {\em Econometrica\/}~{\em 77\/}(5), 1481--1512.

\bibitem[\protect\citeauthoryear{Kleven}{Kleven}{2016}]{Kleven2016}
Kleven, H.~J. (2016).
\newblock Bunching.
\newblock {\em Annual Review of Economics\/}~{\em 8}, 435--464.

\bibitem[\protect\citeauthoryear{Kleven and Waseem}{Kleven and Waseem}{2013}]{KlevenWaseem2013}
Kleven, H.~J. and M.~Waseem (2013).
\newblock Using notches to uncover optimization frictions and structural elasticities: {T}heory and evidence from {P}akistan.
\newblock {\em The Quarterly Journal of Economics\/}~{\em 128\/}(2), 669--723.

\bibitem[\protect\citeauthoryear{McCrary}{McCrary}{2008}]{McCrary2008}
McCrary, J. (2008).
\newblock Manipulation of the running variable in the regression discontinuity design: {A} density test.
\newblock {\em Journal of Econometrics\/}~{\em 142\/}(2), 698--714.

\bibitem[\protect\citeauthoryear{Newey and McFadden}{Newey and McFadden}{1994}]{NeweyMcFadden1994}
Newey, W.~K. and D.~McFadden (1994).
\newblock Large sample estimation and hypothesis testing.
\newblock In R.~F. Engle and D.~L. McFadden (Eds.), {\em Handbook of Econometrics}, Volume~4, pp.\  2111--2245. Amsterdam: Elsevier.

\bibitem[\protect\citeauthoryear{Parzen}{Parzen}{1979}]{parzen:1979}
Parzen, E. (1979).
\newblock Nonparametric statistical data modelling.
\newblock {\em Journal of the American Statistical Association\/}~{\em 74\/}(365), 105--121.

\bibitem[\protect\citeauthoryear{Rothe and Wied}{Rothe and Wied}{2020}]{rothewied:2020}
Rothe, C. and D.~Wied (2020).
\newblock Estimating derivatives of function-valued parameters in a class of moment condition models.
\newblock {\em Journal of Econometrics\/}~{\em 217\/}(1), 1--19.

\bibitem[\protect\citeauthoryear{Saez}{Saez}{2010}]{Saez2010}
Saez, E. (2010).
\newblock Do taxpayers bunch at kink points?
\newblock {\em American Economic Journal: Economic Policy\/}~{\em 2\/}(3), 180--212.

\bibitem[\protect\citeauthoryear{{Socio-Economic Panel (SOEP)}}{{Socio-Economic Panel (SOEP)}}{2022}]{soep:2022}
{Socio-Economic Panel (SOEP)} (2022).
\newblock Version 37, data from 1984-2020 (soep-core v37, eu edition).
\newblock DOI: 10.5684/soep.core.v37eu.

\bibitem[\protect\citeauthoryear{van Der~Vaart and Wellner}{van Der~Vaart and Wellner}{1996}]{vdVW1996}
van Der~Vaart, A.~W. and J.~A. Wellner (1996).
\newblock {\em Weak convergence}.
\newblock Springer.

\bibitem[\protect\citeauthoryear{Wasserman}{Wasserman}{2006}]{Wasserman2006}
Wasserman, L. (2006).
\newblock {\em All of Nonparametric Statistics}.
\newblock New York: Springer.

\bibitem[\protect\citeauthoryear{Wied}{Wied}{2024}]{wied:2023}
Wied, D. (2024).
\newblock Semiparametric distribution regression with instruments and monotonicity.
\newblock {\em Labour Economics\/}~{\em 90}, 102565.

\bibitem[\protect\citeauthoryear{Wooldridge}{Wooldridge}{2015}]{Wooldridge2015}
Wooldridge, J.~M. (2015).
\newblock Control function methods in applied econometrics.
\newblock {\em Journal of Human Resources\/}~{\em 50\/}(2), 420--445.

\end{thebibliography}

\newpage

\appendix
\counterwithin{assumption}{section}\counterwithin{theorem}{section}\counterwithin{lemma}{section}
\counterwithin{proposition}{section}\counterwithin{corollary}{section}\counterwithin{equation}{section}
\counterwithin{remark}{section}
\sloppy

\section{Proofs}\label{app:proofs}

Appendix~\ref{app:ass} states the assumptions and Appendix~\ref{app:aux} the auxiliary lemmas used in Appendices~\ref{app:rw}--\ref{app:B3} to prove Theorems~\ref{thm:equiv} and~\ref{thm:rbc}. The Supplement verifies the uniform IV-DR linear representation and contains the
proofs of the remaining lemmas and of the identity Eq.~\eqref{eq:rbc}, the construction of the standard errors and critical
values, and further results.

\subsection{Assumptions and notation}\label{app:ass}

Fix $(x,y_2)$ and $\bar h>0$, and let $\cY_{\bar h}=[y_L-\bar h,y_U+\bar h]$. Moreover, let $v(W;\pi)$ be the control
as a function of the first-stage parameter $\pi$, so that $V=v(W;\pi)$ at $\pi=\pi_0$. Next, we set
$\tilde X(\pi)=\ell(X,Y_2,v(W;\pi))$, $\tilde x(\pi)=\ell(x,y_2,v(W;\pi))$, $\tilde X=\tilde X(\pi_0)$ and
$\tilde x=\tilde x(\pi_0)$. The log-likelihood $\mathcal L(y,W;\theta,\pi)$ and the score $s(y,W;\theta,\pi)$ are those defined in Eqs.~\eqref{eq:loglik} and~\eqref{eq:score}
of Section~\ref{sec:rw} with $\tilde X(\pi)$ in place of $\tilde X$.

\begin{assumption}\label{ass:dr}\mbox{}
\begin{enumerate}
\item The {\sf IID} sample $\{W_1,\dots,W_n\}$ are independent copies of $W$.
\item $\ell(x,y_2,v)$ is twice continuously differentiable in $v$, and $v(W;\pi) = v(X,Y_2,Z;\pi)$ is twice continuously differentiable in $\pi$ on a neighbourhood $\mathcal N$ of $\pi_0$. Moreover,
\[
\ssup_{\pi\in\mathcal N}\mmax(\|\partial_\pi^k\tilde X(\pi)\|,\|\partial_\pi^k\tilde x(\pi)\|)\le M(W), \qquad k = 0,1,2,
\]
where $M(W)$ is a function of $(X,Y_2,Z)$ with $\E[M(W)^{2q}]<\infty$ for some $q\ge4$.
\item $\hat\pi-\pi_0=n^{-1}\sum_{i=1}^n\zeta(W_i)+O_p(n^{-1})$, with $\E[\zeta(W)]=0$ and $\E[\|\zeta(W)\|^q]<\infty$ for $q$ from part 2).
\item For each $y\in\cY_{\bar h}$, $\theta(y)$ lies in the interior of a compact set $\Theta$, and
$\E[\tilde X\tilde X']$ is nonsingular.
\item Given $(X,Y_2,Z)$, $Y$ has a conditional density that is bounded and continuous in $y$ on $\cY_{\bar h}$.
\end{enumerate}
\end{assumption}

Because the DR model is correctly specified, Assumption~\ref{ass:dr} 4) implies that $\theta(y)$ uniquely maximizes
$\E[\mathcal L(y,W;\theta,\pi_0)]$ and that $-J(y)=\E[\lambda(\tilde X'\theta(y))\omega(\tilde X'\theta(y))\tilde X\tilde X']$,
with $J(y)=\E[\partial_\theta s(y,W;\theta(y),\pi_0)]$, is positive definite, which, by continuity, implies that its eigenvalues are bounded
away from zero uniformly in $y\in\cY_{\bar h}$.

Let $\ell_n=\log n$, write $\mathbb P_n$ for the empirical measure, $P$ for expectation, and $\mathbb G_n=\sqrt n(\mathbb P_n-P)$. Set $F(y)=\E[\Lambda(\tilde x'\theta(y))]$. Throughout, $\hF$ denotes the estimator of
Steps 1--3 of Section~\ref{sec:dr}, {\it before} monotonization, and $\hF_{\sf M}$ its monotonized counterpart (Step 4), from which
the density estimators are computed.

\begin{assumption}\label{ass:band}\mbox{}
\begin{enumerate}
\item $F(\cdot\mid x,y_2)$ is four times continuously differentiable on $\cY_{\bar h}$ and
$\iinf_{y\in\cY_{\bar h}}f(y\mid x,y_2)>0$.
\item $\hF$ admits the uniform representation
\begin{equation}\label{eq:bahad}
\sqrt n(\hF(y)-F(y))=\frac1{\sqrt n}\sum_{i=1}^n\Psi(y,W_i)+R_n(y),
\end{equation}
with $\ssup_{y\in\cY_{\bar h}}|R_n(y)|=O_p(n^{-1/2}\ell_n)$, $\E[\Psi(y,W)]=0$, and
\begin{equation}\label{eq:psi-decomp}
\Psi(y,W)=\kappa(y,W)\,1\{Y\le y\}+\Psi^s(y,W),
\end{equation}
where $\kappa(y,W)$ depends on $W$ only through $\tilde X$, $\kappa(\cdot,W)$ and $\Psi^s(\cdot,W)$ are continuously
differentiable on $\cY_{\bar h}$, and $\mmax(|\kappa|,|\partial_y\kappa|,|\Psi^s|,|\partial_y\Psi^s|)\le M(W)$ with
$\E[M(W)^q]<\infty$ for some $q\ge4$.
\item The conditional density $f_{Y\mid\tilde X}(y\mid\tilde x)$ exists and is bounded and continuous in $y$ on
$\cY_{\bar h}$, and $\sigma^2_\Psi(y)=\E[\kappa(y,W)^2f_{Y\mid\tilde X}(y\mid\tilde X)]$ is continuous and bounded away
from zero on $\cY$.
\item $K$ is a symmetric probability density, supported on $[-1,1]$ and Lipschitz continuous on $\mathbb R$.
\item $\hF_{\sf M}$ is the monotonization of $\hF$ on a compact interval $\mathcal A=[a_L,a_U]\supseteq\cY_{\bar h}$,
and $\ssup_{a\in\mathcal A}|\hF(a)-F(a)|=o_p(1)$.
\end{enumerate}
\end{assumption}

The decomposition in Eq.~\eqref{eq:psi-decomp} separates the nonsmooth contribution to the influence function $\Psi$ of the threshold-specific DR estimation on the one hand from the smooth contributions on the other hand (the first-stage estimation of the control function and averaging over the control). After local differentiation, only the former determines the leading stochastic term of the density estimator. For finite-dimensional IV-DR first stages, Section~S1 of the Supplement verifies Part 2 under Assumption~\ref{ass:dr} and gives the explicit influence function.
Part 5 requires uniform consistency on all of $\mathcal A$, not only on $\cY_{\bar h}$, because both monotone
rearrangement and isotonic regression act globally. Under Part 5, Lemma~\ref{lem:iso} shows that either method changes
$\hF$ on $\cY_h$ by $o_p(n^{-1/2})$ and the density estimators by $O_p(1/(nh^2))$. Part 5 holds if Parts 4 and 5 of
Assumption~\ref{ass:dr} hold on $\mathcal A$, because the uniform IV-DR representation established in the Supplement then gives
$\ssup_{a\in\mathcal A}|\hF(a)-F(a)|=O_p(n^{-1/2})$.

\subsection{Auxiliary lemmas}\label{app:aux}

\subsubsection{Monotonization}\label{app:iso}

Lemma~\ref{lem:iso} bounds the effect of monotonizing $\hF$ on $\mathcal A$ by monotone rearrangement
\citep{CFG2010,dette:2008} or isotonic regression with equal weights \citep{wied:2023}.
Part (a) bounds the effect on the density estimators, while part (b) establishes first-order equivalence
of the original and monotonized DSF on the interval used for local polynomial smoothing.

\begin{lemma}\label{lem:iso}
Let Assumption~\ref{ass:band} hold. Then
\begin{enumerate}[label=\textnormal{($\alph*$)}]
\item $\ssup_{y\in\cY}|\D_{h,p}(\hF_{\sf M}-\hF)(y)|=O_p(1/(nh^2))$.
\item $\ssup_{a\in\cY_h}|\hF_{\sf M}(a)-\hF(a)|=o_p(n^{-1/2})$.
\end{enumerate}
\end{lemma}

\subsubsection{Local polynomial smoothing}\label{app:B2}

Assumption~\ref{ass:band} 2) gives the uniform linear representation of the estimated DSF,
while Lemma~\ref{lem:iso} bounds the effect of monotonization. The following lemma
combines these results to obtain the leading influence function, asymptotic variance and smoothing biases of the density estimator.
Technical regularity bounds are established in Section~S1 of the Supplement.

\begin{lemma}\label{lem:lp}
Let Assumption~\ref{ass:band} hold, $p\in\{1,2,3\}$ and $h\to0$ with $h\ell_n=O(1)$. Put
$\psi_{h,p}(y,W)=\sqrt h\,\D_{h,p}\Psi(\cdot,W)(y)$. Uniformly in $y\in\cY$:
\begin{enumerate}[label=\textnormal{($\alph*$)}]
\item The density estimator has the linear representation
\begin{equation}\label{eq:lin}
\sqrt{nh}\,(\hat f_p(y)-\D_{h,p}F(y))=\frac1{\sqrt n}\sum_{i=1}^n\psi_{h,p}(y,W_i)+O_p((nh^3)^{-1/2}).
\end{equation}
Its influence function decomposes as
\begin{equation}\label{eq:apsi}
\psi_{h,p}(y,W)=\kappa(y,W)\,h^{-1/2}\Kb_p\Big(\frac{Y-y}h\Big)+\sqrt h\,a_{h,p}(y,W),
\end{equation}
where $\Kb_p$ is defined in Eq.~\eqref{eq:eqkern} and $|a_{h,p}(y,W)|\le CM(W)$.
\item The leading term satisfies
$\E[\kappa(y,W)h^{-1}\Kb_p((Y-y)/h)]=m_{h,p}(y)$, and
\begin{equation}\label{eq:sigma}
\sigma^2_{h,p}(y)=\E[\psi_{h,p}(y,W)^2]=\sigma^2_\Psi(y)R(\Kb_p)+o(1),
\end{equation}
where $R(g)=\int g(t)^2\,dt$.
\item The smoothing biases satisfy
$\D_{h,1}F(y)-f(y)=C_Kh^2f''(y)+o(h^2)$ and
$\D_{h,3}F(y)-f(y)=O(h^3)$, with $\D_{h,2}F=\D_{h,1}F$.
\end{enumerate}
\end{lemma}

For a symmetric kernel, $w_1(t)=w_2(t)=t/\mu_2$ and $w_3(t)=w_4(t)=(\mu_6t-\mu_4t^3)/\Delta_K$, with
$\Delta_K=\mu_2\mu_6-\mu_4^2>0$. Hence $\hat f_1=\hat f_2$ at interior points, and this estimator is nonnegative because
$\hF_{\sf M}$ is monotone.

\subsection{Proof of Theorem~\ref{thm:equiv}}\label{app:rw}

To prove the theorem, we first show that both estimators share the same leading stochastic term, then derive their smoothing biases and the joint limit distribution. Put $d(y,Y)=h^{-1}\Kb_p((Y-y)/h)$. Let
$\vartheta_\kappa(y)=(\theta(y),\pi_0,A(y),J(y))$ and
$\hat\vartheta_\kappa(y)=(\hat\theta(y),\hat\pi,\hat A(y),\hat J(y))$.
The weights satisfy $\kappa(y,W)=k(W;\vartheta_\kappa(y))$ and
$\hat\kappa(y,W)=k(W;\hat\vartheta_\kappa(y))$, where
$k(W;\theta,\pi,a,j)=-a'j^{-1}\tilde X(\pi)\omega(\tilde X(\pi)'\theta)$.
Set $\bar M(W)=C(1+M(W))^3$. The smoothness bounds established in Section~S1 of the
Supplement give $\|\partial_{\vartheta_\kappa}k(W;\vartheta_\kappa)\|\le\bar M(W)$ in a neighborhood of the population values. Lemma S.1 of the Supplement gives
$\ssup_y\|\hat\vartheta_\kappa(y)-\vartheta_\kappa(y)\|=O_p(n^{-1/2})$.
Consequently, the mean value theorem yields
$\ssup_y|\hat\kappa(y,W)-\kappa(y,W)|\le\bar M(W)O_p(n^{-1/2})$.

In what follows, we use the following results on empirical processes: A class $\mathcal H$ with envelope $H$ is VC-type with characteristics $(A,v)$ if
\[
\ssup_Q N(\mathcal H,\|\cdot\|_{Q,2},\varepsilon\|H\|_{Q,2})
\le (A/\varepsilon)^v,\qquad \varepsilon\in(0,1],
\]
where $N$ is the covering number and $Q$ ranges over finitely supported probability measures
\citep{chernozhukov:2014b}. Two tools are used. First, a class $\{g_t:t\in T\}$ with bounded
$T\subset\mathbb R^k$, $|g_t|\le G$ and $|g_t-g_{t'}|\le LG\|t-t'\|$, $L\ge1$, is VC-type
with characteristics $(CL,k)$ \citep[Theorem 2.7.11]{vdVW1996}. Second, for a pointwise
measurable VC-type class $\mathcal H$ with $\ssup_{g\in\mathcal H}Pg^2\le
\sigma^2\le\|H\|_{P,2}^2$, Corollary 5.1 of \citet{chernozhukov:2014b} gives, with
$L_\sigma=\log(A\|H\|_{P,2}/\sigma)$,
\begin{equation}\label{eq:maxineq}
\E\big[\ssup_{g\in\mathcal H}|\mathbb G_ng|\big]
\le C\Big(\sigma\sqrt{vL_\sigma}
+\frac{vL_\sigma}{\sqrt n}
\|\mmax_{i\le n}H(W_i)\|_2\Big),
\end{equation}
where the last norm is taken under the joint distribution of the sample.

\textbf{Proof of Theorem~\ref{thm:equiv} (a)}. We show first that, uniformly in $y\in\cY$,
\begin{equation}\label{eq:rwlin}
\sqrt{nh}\,(\hat f_{\mathsf{RW},p}(y)-m_{h,p}(y))=\frac1{\sqrt n}\sum_{i=1}^n\psi^{\mathsf{RW}}_{h,p}(y,W_i)
+O_p(h^{1/2}),
\end{equation}
where $\psi^{\mathsf{RW}}_{h,p}(y,W)=\sqrt h(\kappa(y,W)d(y,Y)-m_{h,p}(y))$.
Since $\hat f_{\mathsf{RW},p}(y)=\mathbb P_n[\hat\kappa(y,\cdot)d(y,\cdot)]$ and, by Lemma~\ref{lem:lp}(b),
$\E[\kappa(y,W)d(y,Y)]=m_{h,p}(y)$,
\[
\sqrt{nh}\,(\hat f_{\mathsf{RW},p}(y)-m_{h,p}(y))=\frac1{\sqrt n}\sum_{i=1}^n\psi^{\mathsf{RW}}_{h,p}(y,W_i)
+\sqrt{nh}\,\mathbb P_n[(\hat\kappa-\kappa)(y,\cdot)d(y,\cdot)],
\]
so that it suffices to show that $\ssup_y|\mathbb P_n[(\hat\kappa-\kappa)(y,\cdot)d(y,\cdot)]|=O_p(n^{-1/2})$. By the mean value theorem, this is bounded from above by $\ssup_y\|\hat\vartheta_\kappa(y)-\vartheta_\kappa(y)\|\ssup_y\mathbb P_ng_y$, $g_y=\bar M|d(y,\cdot)|$. Since $\bar M$ is a function
of $(X,Y_2,Z)$, Assumption~\ref{ass:dr} 5) gives $\ssup_yPg_y\le C$ and $\ssup_yPg_y^2\le Ch^{-1}$, and $\{g_y\}$ is
VC-type with envelope $Ch^{-1}\bar M$ and characteristics $(C/h,1)$. The maximal inequality \eqref{eq:maxineq} and
$\|\mmax_{i\le n}\bar M(W_i)\|_2\le Cn^{3/(2q)}$ give $\ssup_y|(\mathbb P_n-P)g_y|=O_p((\ell_n/(nh))^{1/2}+n^{3/(2q)}\ell_n
/(nh))=o_p(1)$ so that $\ssup_y\mathbb P_ng_y\le\ssup_yPg_y+o_p(1)=O_p(1)$ and hence
$\ssup_y|\mathbb P_n[(\hat\kappa-\kappa)(y,\cdot)d(y,\cdot)]|=O_p(n^{-1/2})$.

Next, by Lemma~\ref{lem:lp}~(a), (b), and $\E[\psi_{h,p}]=0$,
$\psi_{h,p}-\psi^{\mathsf{RW}}_{h,p}=\sqrt h(a_{h,p}-\E[a_{h,p}])$. In view of Eqs.~\eqref{eq:lin} and~\eqref{eq:rwlin},
$\sqrt{nh}((\hat f_p-\D_{h,p}F)(y)-(\hat f_{\mathsf{RW},p}-m_{h,p})(y))=\sqrt h\,\mathbb G_na_{h,p}(y,\cdot)
+O_p((nh^3)^{-1/2}+h^{1/2})$ uniformly in $y$. By the Lipschitz bound for $a_{h,p}$ established in Section~S1 of the Supplement, $\{a_{h,p}(y,\cdot):y\in\cY\}$ is VC-type with envelope $CM$ and
characteristics $(C/h,1)$, and Eq.~\eqref{eq:maxineq} yields $\ssup_y|\mathbb
G_na_{h,p}(y,\cdot)|=O_p(\ell_n^{1/2})$. This proves the bound in Part (a). Since $\E[(\psi_{h,p}-\psi^{\mathsf{RW}}_{h,p})^2]\le
Ch$, the variance of $\psi^{\mathsf{RW}}_{h,p}(y,W)$ differs from $\sigma^2_{h,p}(y)$ by $O(h^{1/2})$, so that both leading
terms have the limiting variance $\sigma^2_p(y)$ by Eq.~\eqref{eq:sigma}.

\textbf{Proof of Theorem~\ref{thm:equiv} (b) and (c)}.We first derive the bias terms. By Lemma~\ref{lem:lp}~(c), $\D_{h,2}F-f=h^2\mathcal B+o(h^2)$ and
$\D_{h,3}F-f=O(h^3)$ uniformly on $\cY$. Since $m_{h,p}(y)=\int\Kb_p(s)m_y(y+sh)\,ds$ and $m_y(y)=f(y)$, a Taylor
expansion of $m_y$ and the moments of $\Kb_p$ give $m_{h,2}(y)-f(y)=h^2\mathcal B_{\mathsf{RW}}(y)+o(h^2)$ and
$m_{h,3}(y)-f(y)=o(h^3)$, which is $O(h^3)$ uniformly in $y$ under the bound on $\partial_t^3m_y$ in (c). At
$h=cn^{-1/5}$, $\sqrt{nh}\,h^2=c^{5/2}$, so that the scaled biases of $\hat f_2$ and $\hat f_{\mathsf{RW},2}$ converge to
$c^{5/2}\mathcal B(y)$ and $c^{5/2}\mathcal B_{\mathsf{RW}}(y)$, as in (b). For $p=3$ and $h\asymp n^{-\tau}$,
$\sqrt{nh}\,h^3\asymp n^{(1-7\tau)/2}\to0$ for $\tau>1/7$, so that both biases vanish, as in (c). For undersmoothing in
(b), $d_y=f-m_y$ vanishes at $y$ and $\Kb_2$ is even, so that
$|\D_{h,2}F(y)-m_{h,2}(y)|\le\frac{h^2}2\ssup_{|t-y|\le h}|d_y''(t)|\int s^2|\Kb_2(s)|\,ds$, uniformly in $y$ under
the bound on $\partial^2_tm_y$, and $\sqrt{nh}\,h^2\asymp n^{(1-5\tau)/2}\to0$ for $\tau>1/5$.

Parts (b) and (c) combine the proof of (a) with the bias terms just derived. Let
$\zeta_n(W)=\kappa(y,W)h^{-1/2}\Kb_p((Y-y)/h)$. Since $\psi^{\mathsf{RW}}_{h,p}=\zeta_n-\sqrt h\,m_{h,p}$ and
$\psi_{h,p}=\zeta_n+\sqrt h\,a_{h,p}$ with $\sqrt h\,\mathbb G_na_{h,p}=O_p((h\ell_n)^{1/2})$, Eqs.~\eqref{eq:lin}
and~\eqref{eq:rwlin} give
\begin{align*}
\sqrt{nh}(\hat f_p-f)(y)&=\mathbb G_n\zeta_n+\sqrt{nh}(\D_{h,p}F-f)(y)+o_p(1),\\
\sqrt{nh}(\hat f_{\mathsf{RW},p}-f)(y)&=\mathbb G_n\zeta_n+\sqrt{nh}(m_{h,p}-f)(y)+o_p(1).
\end{align*}
By Lemma~\ref{lem:lp}(b) and the fourth-moment bound derived in Section~S1 of the Supplement,
$\Var\zeta_n(W)\to\sigma_p^2(y)$ and $\E[\zeta_n(W)^4]\le Ch^{-1}$, so that Lyapunov's
condition holds and $\mathbb G_n\zeta_n\to_dZ_p\sim {\cal N}(0,\sigma^2_p(y))$. Together with the
limits of the scaled biases, this gives the joint limits in (b) and (c). Subtracting the two lines of the preceding display gives
$\sqrt{nh}(\hat f_p-\hat f_{\mathsf{RW},p})(y)=\sqrt{nh}(\D_{h,p}F-m_{h,p})(y)+o_p(1)$, which converges to
$c^{5/2}(\mathcal B-\mathcal B_{\mathsf{RW}})(y)$ for $p=2$ and $h=cn^{-1/5}$, and to zero for $p=2$ under
undersmoothing, uniformly in $y$ by (a) and the uniform bound on $|\D_{h,2}F-m_{h,2}|$. Finally, by the triangle inequality,
\begin{align*}
\ssup_y\sqrt{nh}|\hat f_3(y)-\hat f_{\mathsf{RW},3}(y)|
\le{}&\ssup_y\sqrt{nh}|(\hat f_3-\D_{h,3}F)(y)-(\hat f_{\mathsf{RW},3}-m_{h,3})(y)|\\
&+\ssup_y\sqrt{nh}|\D_{h,3}F(y)-m_{h,3}(y)|,
\end{align*}
where the first term is $O_p(\sqrt{h\ell_n}+(nh^3)^{-1/2})$ by (a) and the second is $O(\sqrt{nh}\,h^3)$, because
$\D_{h,3}F-f$ and $m_{h,3}-f$ are both $O(h^3)$ uniformly in $y$. This is the bound in (c). \hfill $\Box$

\subsection{Proof of Theorem~\ref{thm:rbc}}
\label{app:B3}

Theorem~\ref{thm:rbc} is an application of the Gaussian approximation results of \citet{chernozhukov:2014b}. In particular, the following lemma combines their Corollary~2.2 and Lemma~2.4 with a uniform linear representation of the estimator that we derived before. Its proof and the extension to estimated standard errors and multiplier critical values are given in the Supplement. For each $n$, let $\vartheta$ be a function on
an index set $\mathcal T$ and $\hat\vartheta$
its estimator. Let $\varphi_n(t,\cdot)$,
$t\in\mathcal T$, satisfy
$\E[\varphi_n(t,W)]=0$, and define
\[
s_n(t)^2=\E[\varphi_n(t,W)^2]>0,
\qquad
g_{n,t}=\varphi_n(t,\cdot)/s_n(t).
\]
Let
\[
T_n=\ssup_{t\in\mathcal T}
\sqrt n\,|\hat\vartheta(t)-\vartheta(t)|/s_n(t),
\]
and let $\mathbb Z_n$ be a centred Gaussian
process with covariance function
$\rho_n(t,t')=\E[g_{n,t}(W)g_{n,t'}(W)]$.
Write $c_n(1-\alpha)$ for the $(1-\alpha)$
quantile of $\ssup_t|\mathbb Z_n(t)|$ and
\[
d_n(t,t')
=\bigl(2-2\rho_n(t,t')\bigr)^{1/2}
\]
for its canonical semimetric.

\begin{lemma}[Gaussian approximation]\label{lem:ga}
Suppose that, for some $q\ge4$ and constants
$c_A,\delta>0$,
\begin{enumerate}[label=\textnormal{($\alph*$)}]
\item
\[
\ssup_{t\in\mathcal T}
\left|
\frac{\sqrt n(\hat\vartheta(t)-\vartheta(t))}
{s_n(t)}
-\mathbb G_ng_{n,t}
\right|
=o_p(\ell_n^{-1/2}).
\]
\item
The class $\{g_{n,t}:t\in\mathcal T\}$ is
pointwise measurable and VC-type with envelope
$G_n$ and characteristics $(A_n,v)$, where
$v$ does not depend on $n$ and
$\log A_n\le c_A\ell_n$.
There is $b_n\ge1$ such that
\[
\ssup_t\E[|g_{n,t}(W)|^k]\le b_n^{k-2},
\quad k=3,4,
\]
and
\[
\|G_n\|_{P,q}\le b_n,
\qquad
b_n^2\le n^{1-2/q-\delta}.
\]
\end{enumerate}
Then
\[
\ssup_{x\in\mathbb R}
\left|
\Pp(T_n\le x)
-\Pp\left(\ssup_t|\mathbb Z_n(t)|\le x\right)
\right|\longrightarrow0,
\]
and
\[
\Pp\left(
\vartheta(t)\in
\left[
\hat\vartheta(t)\pm
\frac{c_n(1-\alpha)s_n(t)}{\sqrt n}
\right]
\text{ for all }t\in\mathcal T
\right)\longrightarrow1-\alpha.
\]
\end{lemma}

\textbf{Proof of Theorem~\ref{thm:rbc}.}
This is a direct application of Lemma~\ref{lem:ga} with
$\mathcal T=\cY$, $\vartheta=f$,
$\hat\vartheta=\hat f_3$,
$\varphi_n=h^{-1/2}\psi_{h,3}$ and
$s_n=h^{-1/2}\sigma_{h,3}$.
Then
$s_n/\sqrt n=\sigma_{h,3}/\sqrt{nh}$,
$\mathbb Z_n=\mathbb G_{h,3}$ and
$c_n(1-\alpha)=c_{1-\alpha}$.
It remains to verify (a) and (b). By Lemma~\ref{lem:lp}(b) and
Assumption~\ref{ass:band} 3),
$\sigma_{h,3}$ is bounded away from zero
for sufficiently small $h$. Part (a): Lemma~\ref{lem:lp}(a),(c) gives
\(
O_p(
(nh^3)^{-1/2}+\sqrt{nh}\,h^3
)
=o_p(\ell_n^{-1/2})
\)
for $\tau\in(1/7,1/3)$. Part (b): By the envelope, Lipschitz and moment bounds established in the proof of Lemma~\ref{lem:lp} in the Supplement,
$g_{n,y}=\psi_{h,3}(y,\cdot)/\sigma_{h,3}(y)$
is continuous in $y$, hence pointwise measurable,
and satisfies
\[
|g_{n,y}|\le Ch^{-1/2}M,
\qquad
|g_{n,y}-g_{n,z}|
\le Ch^{-2}M|y-z|.
\]
Thus the class is VC-type with envelope
$Ch^{-1/2}M$ and characteristics
$(Ch^{-3/2},1)$.
Moreover, \(\ssup_y\E[|g_{n,y}(W)|^k]
\le Ch^{1-k/2},
\), $k=3,4.$
Taking $b_n=Ch^{-1/2}$ gives
$\log A_n=O(\ell_n)$ and
$b_n^2=O(n^\tau)$.
Since $\tau<1/3<1-2/q$, condition (b)
holds for some $c_A,\delta>0$.
The result follows from Lemma~\ref{lem:ga}.
\hfill $\Box$

\end{document}